\documentclass[12pt]{article}
\usepackage[T1]{fontenc}
\usepackage[utf8]{inputenc}
\usepackage[english]{babel}
\usepackage{float}
\usepackage{amsmath}
\usepackage{amsthm}
\usepackage{amssymb}
\usepackage{geometry}
\usepackage{setspace}
\usepackage[authoryear]{natbib}
\usepackage[unicode=true,pdfusetitle,
 bookmarks=true,bookmarksnumbered=false,bookmarksopen=false,
 breaklinks=false,pdfborder={0 0 0},pdfborderstyle={},backref=false,colorlinks=false]
 {hyperref}

\makeatletter

\let\SF@@footnote\footnote
\def\footnote{\ifx\protect\@typeset@protect
    \expandafter\SF@@footnote
  \else
    \expandafter\SF@gobble@opt
  \fi
}
\expandafter\def\csname SF@gobble@opt \endcsname{\@ifnextchar[
  \SF@gobble@twobracket
  \@gobble
}
\edef\SF@gobble@opt{\noexpand\protect
  \expandafter\noexpand\csname SF@gobble@opt \endcsname}
\def\SF@gobble@twobracket[#1]#2{}

\theoremstyle{plain}
\newtheorem{prop}{\protect\propositionname}
\theoremstyle{plain}
\newtheorem{cor}{\protect\corollaryname}
\theoremstyle{definition}
\newtheorem{defn}{\protect\definitionname}
\theoremstyle{plain}
\newtheorem{lem}{\protect\lemmaname}

\bibpunct{(}{)}{,}{a}{,}{,}
\usepackage{url}
\theoremstyle{plain}

\usepackage{lscape}
\usepackage[bottom]{footmisc}
\usepackage{multirow}
\usepackage{array}

\newtheorem{assumption}{Assumption}

\newtheorem{ass}{Assumption}

\makeatother

\providecommand{\corollaryname}{Corollary}
\providecommand{\definitionname}{Definition}
\providecommand{\lemmaname}{Lemma}
\providecommand{\propositionname}{Proposition}

\begin{document}
\title{Welfare Analysis in Non-Quasi-Linear Discrete Choice Models and Quasi-Linear Approximation}
\author{Takeshi Fukasawa\thanks{Waseda Institute for Advanced Study, Waseda University, 1-21-1, Nishiwaseda, Shinjuku, Tokyo, Japan; fukasawa3431@gmail.com}}
\maketitle
\begin{abstract}
The current study investigates welfare analysis and demand estimation in discrete choice models with non-quasi-linear utility, without requiring analysts to explicitly specify consumers’ budget values. Regarding welfare, this study derives formulas for consumer welfare measures (compensating and equivalent variation) that depend solely on demand functions expressed as functions of prices. It then discusses their implications, including the relationship with consumer surplus, welfare losses from taxes, subsidies, and market power, as well as the validity of the quasi-linear utility approximation. The study shows that models with linear price specifications can be justified when product prices fall within a relatively narrow range, in which linearity generally provides a sufficiently accurate approximation even in the presence of underlying nonlinearity.

\end{abstract}
\pagebreak{}

\section{Introduction\label{sec:Introduction}}

Discrete choice models form the basis of many economic analyses. Recent empirical studies (e.g., \citet{bjornerstedt2016does}, \citet{griffith2018income}, \citet{birchall2024estimating}, \citet{kaneko2025demand}) highlight the importance of specifying flexible demand structures that incorporate income effects, going beyond the quasi-linear utility specification widely applied in the literature. Flexible specifications enables more flexible and more accurate estimation of price elasticities of demand, cost pass-through, and consumer welfare changes. However, theoretical analyses of non-quasi-linear utility models, especially regarding welfare analysis, remain, to the best of my knowledge.

The current study investigates welfare analysis in unit-demand discrete choice models with non-quasi-linear utility. Regarding welfare, the current study derives general formulas for consumer welfare---compensating variation(CV) and equivalent variation(EV)---that depend solely on demand functions expressed as functions of prices, building on formulas developed by \citet{dagsvik2005compensating}, \citet{bhattacharya2018empirical}, and \citet{kamat2026estimating}. The proposed formulas involve only one-dimensional integrals and can be easily implemented in empirical applications.\footnote{The proposed method is analogous to Marshallian consumer surplus in that it allows explicit computation of welfare changes without specifying consumer income. However, unlike Marshallian consumer surplus---which is not well-defined due to the path dependence of the line integral in cases involving multiple price changes (cf. \citet{bhattacharya2018empirical})---the proposed method is well-defined and path-independent.} It then discusses their implications, including the relationship with consumer surplus, welfare losses from taxes, subsidies, and market power, and the validity of quasi-linear utility approximation. Based on the proposed formulas, the study shows that the total surplus---using compensating variation as consumer welfare measures---decreases in the presence of taxes or price increases due to market power. These properties are consistent with those obtained under continuous-demand models with quasi-linear utility which are widely known in microeconomics.

Although the proposed formulas can be applied to models with non-quasi-linear utility, most of the previous studies have employed quasi-linear models. Hence, it is important to formally investigate the conditions under which a quasi-linear discrete choice model can be approximately justified when the true model involves non-quasi-linearity. The study shows that models with linear price specifications can be justified when product prices fall within a relatively narrow range, in which linearity generally provides a sufficiently accurate approximation even in the presence of underlying nonlinearity. However, when prices span a wider range, the linear approximation may no longer be adequate, making more flexible utility specifications necessary. These discussions suggest that a narrow-price-range condition, distinct from the ``small-budget-share product condition'' emphasized in previous studies, is important for justifying such models.

The contribution of the study is twofold. First, in addition to deriving general formulas for consumer welfare measures, the current study offers practical implications of these formulas, including welfare losses from taxes, subsidies, and market power, which are important for theoretical understanding of welfare analysis in general unit-demand discrete choice models. Second, the current study provides formal discussions on the justification of quasi-linear models, which are widely applied in previous studies even though their validity has not been fully investigated.

\subsection*{Literature}

Our analysis is closely related to studies proposing consumer welfare change formulas. \citet{dagsvik2005compensating} derives compensating variation formulas under the additive separability assumption on utility shocks,\footnote{The formula developed in \citet{dagsvik2005compensating} has been applied in many empirical studies (e.g., \citet{chattopadhyay2009random}, \citet{griffith2018income}, \citet{kaneko2025demand}).\\
Prior to the development of such analytical formulas, practitioners typically resorted to intensive simulations of idiosyncratic shocks (\citet{mcfadden1995computing}), as discussed in \citet{herriges1999nonlinear}. A representative consumer approach (\citet{morey1993repeated}) has been the alternative, although it may not coincide with CV (\citet{herriges1999nonlinear}, \citet{zhao2018representative}). In the literature, a transition choice probability-based CV formula (\citet{de2011transition}), CV bounds (\citet{mcfadden1995computing}, \citet{batley2019intuition}), and piecewise linear approximation method (\citet{morey2003simple}) have also been proposed. Note that they required explicit specifications of the budget values.} and \citet{bhattacharya2018empirical} derives CV and EV formulas in general settings. However, one practical problem concerning these formulas is that practitioners need to specify consumers' budget values.\footnote{\citet{capeau2026identifying} proposed general formulas for the class of individual welfare measures, which include CV and EV, although their representation still includes budget values.} As discussed above, analysts often lack observations on true budget values, and assessing the necessity of such specifications is crucial for identifying the determinants of welfare changes.

\citet{kamat2026estimating} recently proposed a CV change formula for price decreases (e.g., subsidies) that does not require specifying consumers' budget values. Their focus is on enabling nonparametric welfare analysis under discrete and exogenous price variation. The general CV and EV formulas developed in the present study complement this approach by covering a broader class of price changes and model environments, within which their expression arises as a particular instance. Moreover, the general formulas allow us to derive additional practical implications, including connections to consumer surplus, properties of welfare loss, second-order approximations, and conditions under which quasi-linear utility provides an accurate welfare approximation.

Studies formally examining the conditions under which quasi-linear utility provides a good approximation to the true underlying utility are scarce in the context of discrete choice models, to our knowledge. As discussed in \citet{berry1999voluntary} and \citet{miravete2023elasticity}, quasi-linear utility can be approximately derived via a first\nobreakdash-order Taylor expansion when product prices are sufficiently small relative to the budget. However, this ``small-budget-share condition'' is unlikely to hold for expensive products, which account for a substantial share of economic activity and are of particular interest to analysts and policymakers.\footnote{Relatedly, \citet{willig1976consumer} derived approximation errors for consumer surplus relative to compensating or equivalent variation in continuous-demand settings. \citet{brown2007nonparametric} studied conditions under which individual and aggregate demand data can be rationalized by quasi-linear or homothetic utility in continuous-demand models. \citet{allen2026satisficing} analyzed approximation errors in quasi-linear models arising from consumer misoptimization. \citet{howard2025linear} investigates the direction of bias in willingness\nobreakdash-to\nobreakdash-pay (WTP) measures induced by the use of quasi-linear utility in discrete choice models.} 

The present study is also related to recent empirical work that incorporates non-quasi-linear utility to more precisely estimate price elasticities of demand and cost pass-through rates (e.g., \citet{griffith2018income} and \citet{kaneko2025demand}).\footnote{Some studies (e.g., \citet{bjornerstedt2016does}, \citet{birchall2024estimating}) relax the unit-demand assumption in discrete choice models to more flexibly estimate demand functions. \citet{compiani2022market} develops a nonparametric demand estimation method. \citet{miravete2023elasticity} discusses the implications of flexible utility specifications for price elasticities and cost pass-through.} The discussions in the current study clarify the cases in which the use of non-quasi-linear utility models is essential and what information helps identify consumer welfare changes.

\medskip{}

The rest of this paper is organized as follows. Section \ref{sec:Consumer-welfare} presents consumer welfare formulas and their practical implications. Section \ref{sec:Quasi-linear-utility-approximation} discusses the validity of quasi-linear approximation, and Section \ref{sec:Conclusion} finally concludes. The proofs of the statements are shown in Appendix \ref{sec:Proof}. The Supplemental Appendix offers further discussions.

\section{Consumer welfare\label{sec:Consumer-welfare}}

Section \ref{subsec:CV_EV_CS} of the current section shows that, under the general static unit-demand discrete choice models developed in Section \ref{subsec:Model}, consumer welfare---compensating variation (CV) and equivalent variation (EV)---can be represented solely in terms of demand functions, without explicitly depending on consumers' budget or income.\footnote{Supplemental Appendix \ref{subsec:Relationship-with-DK-formula} further clarifies how the unit-demand assumption facilitates the computation of CV and EV.} Note that we should be cautious about potential limitations in empirical applicability due to limited price variation; these issues are discussed in Section \ref{subsec:CV_EV_CS}. Quasi-linear utility, which has been assumed in most previous studies, has several convenient properties, and Section \ref{subsec:Quasi-linear-utility} clarifies these as a special case of the general models. Section \ref{subsec:Practical-implications} discusses practical implications of the formulas developed in the current study, including welfare losses (from taxes, subsidies, and market power) and second-order approximations (e.g., the rule-of-half formula). Section \ref{subsec:Alternative-welfare-measure} examines alternative welfare measures, that may differ from either CV or EV, yet remain theoretically grounded and avoid the limited-price-variation problem. This consideration is useful for assessing the justification of quasi-linear-type models widely applied in the literature, as discussed in Section \ref{sec:Quasi-linear-utility-approximation}.

\subsection{Model\label{subsec:Model}}

We consider a unit-demand discrete choice model. The utility of a consumer with preference $\eta$ and budget $y$ choosing alternative $j$ is given by:

\[
U_{j}\left(y-p_{j},\eta\right),
\]
where $p_{j}$ denotes the alternative $j$'s price. Let $\mathcal{A}$ be the set of alternatives.

Here, define the demand function 

\begin{eqnarray*}
q_{j}\left(\left\{ p_{m}\right\} _{m\in\mathcal{A}}\right) & = & \int\left[1\left(U_{j}\left(y-p_{j},\eta\right)\geq\max_{k\in\mathcal{A}}U_{k}\left(y-p_{k},\eta\right)\right)\right]d\nu\left(\eta,y\right).
\end{eqnarray*}
The term $\nu\left(\eta,y\right)$ denotes the measure of the consumers with preference $\eta$ and budget $y$.

We also define the aggregate market share 
\[
s_{j}\left(\left\{ p_{m}\right\} _{m\in\mathcal{A}}\right)\equiv\int\left[1\left(U_{j}\left(y-p_{j},\eta\right)\geq\max_{k\in\mathcal{A}}U_{k}\left(y-p_{k},\eta\right)\right)\right]dF\left(\eta,y\right),
\]
where $F\left(\eta,y\right)$ denotes the probability measure of consumers with preference $\eta$ and budget $y$. If we let $M$ be the number of consumers in the market, $q_{j}\left(p\right)=M\cdot s_{j}\left(p\right)$ holds for all $j\in\mathcal{A}$.

\subsection{Compensating variation(CV), Equivalent variation(EV), and Consumer surplus(CS)\label{subsec:CV_EV_CS}}

In this section, we consider the consumer welfare change associated with changes in alternatives' prices. Here, let $p$ and $p^{\prime}$ denote vectors of alternatives' prices before and after the change. We define individual-level compensating Variation (CV) and equivalent Variation (EV) as follows:\footnote{The current definition implies that higher product prices lead to negative $cv$, as in \citet{dagsvik2005compensating} and many microeconomics textbooks (e.g., \citet{mas1995microeconomic}). \citet{bhattacharya2018empirical} adopts an alternative definition in which the sign of the value is reversed.}

\begin{eqnarray*}
\max_{j\in\mathcal{A}}U_{j}\left(y-p_{j},\eta\right) & = & \max_{j\in\mathcal{A}}U_{j}\left(y-cv\left(y,\eta\right)-p_{j}^{\prime},\eta\right),
\end{eqnarray*}

\begin{eqnarray*}
\max_{j\in\mathcal{A}}U_{j}\left(y+ev\left(y,\eta\right)-p_{j},\eta\right) & = & \max_{j\in\mathcal{A}}U_{j}\left(y-p_{j}^{\prime},\eta\right),
\end{eqnarray*}

where $cv\left(y,\eta\right)$ and $ev\left(y,\eta\right)$ denote the CV and EV for a consumer with budget $y$ and preference $\eta$.

\medskip{}

In the rest of this paper, we impose the following assumption:

\begin{assumption}

The utility function $U_{j}\left(\cdot,\eta\right)$ is continuous and strictly increasing for all $j\in\mathcal{A}$ and $\eta$.

\label{as:util}
\end{assumption}

Under Assumption \ref{as:util}, we can derive the following statement:
\begin{prop}
\label{prop:cv_ev_distribution}

The marginal distributions of the individual EV and CV are given by

\begin{eqnarray*}
Pr\left(ev\left(y,\eta\right)\leq a\right) & = & \sum_{k\in\mathcal{A}}1\left(p_{k}-p_{k}^{\prime}\leq a\right)\cdot s_{k}\left(\left\{ \min\left\{ p_{j}-a,p_{j}^{\prime}\right\} \right\} _{j\in\mathcal{A}}\right)\\
Pr\left(cv\left(y,\eta\right)\leq a\right) & = & \sum_{k\in\mathcal{A}}1\left(p_{k}-p_{k}^{\prime}\leq a\right)\cdot s_{k}\left(\left\{ \min\left\{ p_{j},p_{j}^{\prime}+a\right\} \right\} _{j\in\mathcal{A}}\right)
\end{eqnarray*}
\end{prop}
Note that the corresponding formulas conditional on budget $y$ are shown in \citet{bhattacharya2018empirical} (cf. Proposition \ref{prop:ev_cv_distribution_y} in Appendix \ref{sec:Proof}).\footnote{Supplemental Appendix \ref{subsec:Relationship-with-DK-formula} demonstrates the relationship with \citet{dagsvik2005compensating}'s formula.}

The aggregate values of CV and EV can also be easily computed by the following formula:
\begin{prop}
\label{prop:Aggregate-CV-EV}Aggregate CV and EV are given by:

\begin{eqnarray*}
EV & = & UM-\int_{L}^{U}\sum_{k\in\mathcal{A}}1\left(p_{k}-p_{k}^{\prime}\leq a\right)\cdot q_{k}\left(\left\{ \min\left\{ p_{j}-a,p_{j}^{\prime}\right\} \right\} _{j\in\mathcal{A}}\right)da\\
CV & = & UM-\int_{L}^{U}\sum_{k\in\mathcal{A}}1\left(p_{k}-p_{k}^{\prime}\leq a\right)\cdot q_{k}\left(\left\{ \min\left\{ p_{j},p_{j}^{\prime}+a\right\} \right\} _{j\in\mathcal{A}}\right)da,
\end{eqnarray*}
\end{prop}
where $U=\max\left\{ \max_{k\in\mathcal{A}}\left(p_{k}-p_{k}^{\prime}\right),0\right\} $ and $L=\min\left\{ \min_{k\in\mathcal{A}}\left(p_{k}-p_{k}^{\prime}\right),0\right\} $.\footnote{The demand function $q_{k}$ generally depends on $\left\{ y_{i}\right\} _{i\in\mathcal{I}}$, where $\mathcal{I}$ denotes the set of consumers. Hence, it is generally represented as $q_{k}\left(\left\{ p_{j}\right\} _{j\in\mathcal{A}},\left\{ y_{i}\right\} _{i\in\mathcal{I}}\right)$. However, the formulas for CV and EV suggest that only the price change matters for identifying these welfare measures, and consumers' budgets are held fixed in the formulas. Therefore, although demand may depend on $\left\{ y_{i}\right\} _{i\in\mathcal{I}}$, the welfare formulas depend only on the price change, and the budget arguments can be suppressed without loss of generality.} 

Using Proposition \ref{prop:Aggregate-CV-EV}, we can derive the following statement, which is useful for applications.\footnote{Formula (b) was shown in \citet{kamat2026estimating}, although the relationship with the change in consumer surplus was not discussed. In subsequent discussion, clarifying this relationship makes it easier to derive further results and implications. }
\begin{cor}
\label{cor:EV_CV_monotone_case}The following statements hold.

(a). (Price increase case) If $\Delta p_{k}\geq0\ \forall k\in\mathcal{A}$, 

\begin{eqnarray*}
EV & = & -\int_{0}^{\max_{k\in\mathcal{A}}\left\{ p_{k}^{\prime}-p_{k}\right\} }\sum_{k\in\mathcal{A}}1\left(p_{k}^{\prime}-p_{k}\geq a\right)q_{k}\left(\left\{ \min\left\{ p_{j}+a,p_{j}^{\prime}\right\} \right\} _{j\in\mathcal{A}}\right)da.
\end{eqnarray*}

This implies that there exists a path $C$ from $p$ to $p^{\prime}$ such that $EV=-\int_{C}q\left(p\right)\cdot dp$, where $C(a)=\left\{ \min\left\{ p_{j}+a,p_{j}^{\prime}\right\} \right\} _{j\in\mathcal{A}}\ \left(a\in\left[0,\max_{k\in\mathcal{A}}\left\{ p_{k}^{\prime}-p_{k}\right\} \right]\right)$. Note that the price of alternative $k$ with $\Delta p_{k}=0$ remains constant along the path.

(b). (Price decrease case) If $\Delta p_{k}\leq0\ \forall k\in\mathcal{A}$,

\begin{eqnarray*}
CV & = & \int_{0}^{\max_{k\in\mathcal{A}}\left\{ p_{k}-p_{k}^{\prime}\right\} }\sum_{k\in\mathcal{A}}1\left(p_{k}-p_{k}^{\prime}\geq a\right)q_{k}\left(\left\{ \min\left\{ p_{j},p_{j}^{\prime}+a\right\} \right\} _{j\in\mathcal{A}}\right)da.
\end{eqnarray*}

This implies that there exists a path $C$ from $p$ to $p^{\prime}$ such that $CV=-\int_{C}q\left(p\right)\cdot dp$, where $C(a)=\left\{ \min\left\{ p_{j},p_{j}^{\prime}+a\right\} \right\} _{j\in\mathcal{A}}\ \left(a\in\left[0,\max_{k\in\mathcal{A}}\left\{ p_{k}-p_{k}^{\prime}\right\} \right]\right)$. Note that price of alternative $k$ with $\Delta p_{k}=0$ remains constant along the path.

(c). (Additional results)

If $\Delta p_{k}\geq0\ \forall k\in\mathcal{A}$, 
\begin{eqnarray}
CV & = & -\int_{0}^{\max_{k\in\mathcal{A}}\left\{ p_{k}^{\prime}-p_{k}\right\} }\sum_{k\in\mathcal{A}}1\left(p_{k}^{\prime}-p_{k}\geq a\right)q_{k}\left(\left\{ \min\left\{ p_{j},p_{j}^{\prime}-a\right\} \right\} _{j\in\mathcal{A}}\right)da.\label{eq:CV_price_increase}
\end{eqnarray}

If $\Delta p_{k}\leq0\ \forall k\in\mathcal{A}$,

\begin{eqnarray}
EV & = & -\int_{0}^{\max_{k\in\mathcal{A}}\left\{ p_{k}-p_{k}^{\prime}\right\} }\sum_{k\in\mathcal{A}}1\left(p_{k}^{\prime}-p_{k}\geq a\right)q_{k}\left(\left\{ \min\left\{ p_{j}-a,p_{j}^{\prime}\right\} \right\} _{j\in\mathcal{A}}\right)da.\label{eq:EV_price_decrease}
\end{eqnarray}
\end{cor}
(d). (Single price change) If only alternative $j$'s price changes,

\begin{eqnarray*}
EV & = & \begin{cases}
-\int_{0}^{\Delta p_{j}}q_{j}\left(p_{j}+a,p_{-j}\right)da & \text{if\ }\Delta p_{j}>0\\
\int_{0}^{\Delta p_{j}}q_{j}\left(p_{j},p_{-j}-a\right)da & \text{if\ }\Delta p_{j}<0
\end{cases}\\
CV & = & \begin{cases}
\int_{0}^{\Delta p_{j}}q_{j}\left(p_{j},p_{-j}-a\right)da & \text{if\ }\Delta p_{j}>0\\
\int_{0}^{-\Delta p_{j}}q_{j}\left(p_{j}^{\prime}+a,p_{-j}\right)da & \text{if\ }\Delta p_{j}<0
\end{cases}
\end{eqnarray*}

In the specific setting where only one alternative's price changes, the path from $p$ to $p^{\prime}$ is unique, while $EV=\Delta CS$ holds in the price increase setting, and $CV=\Delta CS$ holds in the price decrease setting. These results correspond to those in Corollary 1 of \citet{bhattacharya2015nonparametric}.

Corollary \ref{cor:EV_CV_monotone_case} (a) and (b) suggest that EV in the price increase case and CV in the price decrease case can be represented as the line integral of the demand function, as in consumer surplus, by choosing a specific path. As discussed in \citet{bhattacharya2018empirical}, consumer surplus, which is defined as the line integral of the demand function, is generally not well-defined due to the path dependence in the non-quasi-linear utility setting. The results in (a) and (b) suggest that the EV in the price increase case and CV in the price decrease case can take the form of consumer surplus, while remaining theoretically justified.

Note that the formulas proposed in the current subsection involve only one-dimensional integrals. The integrand is piecewise smooth under the assumption of smooth demand functions, and the integrals can be efficiently computed using Gauss-Legendre integration (cf. \citet{judd1998numerical}). Supplemental Appendix \ref{subsec:Computation-CV-EV} further discusses the computation, especially the computational cost.

\subsubsection*{Identification problem based on observed data}

Proposition \ref{prop:Aggregate-CV-EV} indicates that consumer welfare change can be computed when the shape of the demand functions---as functions of prices---is known. However, price variation is sometimes limited in empirical applications, and some formulas cannot be directly applied; thus, caution is required when assessing their practical validity. Note that the formulas in parts (a) and (b) do not suffer from this limitation, and we clarify this point below. 

Concerning the formulas in Corollary \ref{cor:EV_CV_monotone_case}(c), we should be cautious about their empirical applicability, particularly in relation to the outside option. For the price increase case, formula (\ref{eq:CV_price_increase}) suggests that we must evaluate $q_{k}\left(\left\{ \min\left\{ p_{j},p_{j}^{\prime}-a\right\} \right\} _{j\in\mathcal{A}}\right)$ for $a>0$. If demand at prices $\left\{ \min\left\{ p_{j},p_{j}^{\prime}-a\right\} \right\} _{j\in\mathcal{A}}$ is identified, then the formula can be applied to compute CV. However, when the outside option (the no-purchase alternative) is included, we must evaluate a counterfactual scenario in which the outside option price---typically normalized to 0---takes a negative value. Demand under such a scenario is generally not observed in the data, and therefore the formula cannot be applied unless one imposes functional-form assumptions on the demand function or utility function. In contrast, the formula in part (a) does not suffer from this issue. Note that analogous considerations apply to the EV formula in the price-decrease setting.\footnote{Aside from the outside-option price problem, the formulas in part (c) require evaluating demand at points outside the region spanned by the vectors $p$ and $p^{\prime}$. In general, to evaluate counterfactual outcomes at price $p^{\prime}$, demand values at the counterfactual price $p^{\prime}$ must be identified. However, the formulas in part (c) imply that demand must be evaluated at price vectors outside the range spanned by $p$ and $p^{\prime}$. Although such evaluations are possible when sufficient price variation is available, practitioners should be cautious about the domain of prices over which demand can be reliably computed.}\footnote{The representation of the utility function $U_{j}\left(y-p_{j},\eta\right)$ suggests that a decrease in the outside-option price by $\Delta$ is equivalent, in terms of consumers’ decisions, to an increase in budget $y$ by $\Delta$ and an increase in the prices of all other alternatives by $\Delta$. This implies that, if choice probabilities as functions of consumers' budget and prices are available, the lack of outside\nobreakdash-option price variation can be circumvented by exploiting the dependence of choice probabilities on budget (cf. \citet{bhattacharya2018empirical}).}

\subsection{Quasi-linear utility\label{subsec:Quasi-linear-utility}}

When we can assume that the utility function is quasi-linear, we can derive more results. Here, quasi-linearity is defined as follows:
\begin{defn}
\label{def:quasi-linear}(Quasi-linearity) The utility function $\left\{ U_{j}\left(y-p_{j},\eta\right)\right\} _{j\in\mathcal{A}}$ is quasi-linear, if there exists $\alpha\left(y,\eta\right)\in\mathbb{R}$ and $\left\{ b_{k}\left(y,\eta\right)\in\mathbb{R}\right\} _{k\in\mathcal{A}}$ such that $U_{j}\left(y-p_{j},\eta\right)=-\alpha\left(y,\eta\right)p_{j}+b_{j}\left(y,\eta\right)$ for $j\in\mathcal{A}$.
\end{defn}
The term $\alpha\left(y,\eta\right)$ represents the marginal utility of income (budget). Note that the current definition of the quasi-linearity rules out the case where the coefficient of $p_{j}$ is heterogeneous across alternatives. Supplemental Appendix \ref{subsec:Product-dependent-price-coefficient} discusses the case with product-dependent price coefficients.

In the specific case where the utility function is quasi-linear, the change in consumer surplus is path-independent, and $\Delta CS,CV,$ and $EV$ coincide. The following corollary establishes this statement. Although the result is well-known (cf. \citet{anderson1992discrete}, for instance), the contribution of the present study is to clarify that such results can be directly derived from the general formulas without imposing quasi\nobreakdash-linearity a priori (Proposition \ref{prop:Aggregate-CV-EV}).\footnote{\citet{berry2014identification} discuss the identification of consumer welfare change under quasi-linear utility assumption given the identification of demand functions.}
\begin{cor}
\label{cor:quasi-linear}Suppose the utility function is quasi-linear, and let $\alpha\left(y,\eta\right)$ be the marginal utility of income for a consumer with budget $y$ and preference $\eta$. Then, the change in consumer surplus $\Delta CS=-\int_{C:p\rightarrow p^{\prime}}q\left(p\right)\cdot dp$ is path-independent and consequently well-defined, and

\[
\Delta CS=CV=EV=S\left(p^{\prime}\right)-S\left(p\right)
\]
holds, where $S\left(p\right)\equiv\int\frac{1}{\alpha\left(y,\eta\right)}\max_{k\in\mathcal{A}}\left\{ U_{k}\left(y-p_{j},\eta\right)\right\} d\nu\left(y,\eta\right)$ denotes the (scaled) aggregate social surplus function.
\end{cor}
When we consider a quasi-linear random utility model where consumer $i$'s marginal utility of income is $\alpha_{i}$ and the idiosyncratic utility shocks $\epsilon$ follows the Gumbel distribution, $S\left(p\right)=\int\frac{1}{\alpha_{i}}\left[\log\left(\sum_{k\in\mathcal{A}}\exp\left(v_{ij}\left(p_{j}\right)\right)\right)+\gamma\right]d\nu(i)$ holds, where $\gamma$ denotes the Euler's constant and $\nu\left(\cdot\right)$ denotes consumer $i$'s probability measure. Consequently, the well-known log-sum formula 
\[
\Delta CS=CV=EV=M\int\frac{1}{\alpha_{i}}\left[\log\left(\sum_{k\in\mathcal{A}}\exp\left(v_{ij}\left(p_{j}^{\prime}\right)\right)\right)-\log\left(\sum_{k\in\mathcal{A}}\exp\left(v_{ij}\left(p_{j}\right)\right)\right)\right]d\nu(i)
\]
holds under this setting.

\subsection{Practical implications\label{subsec:Practical-implications}}

The formulas presented in the previous subsection provide practical implications, including welfare losses and second-order approximations. This section clarifies these implications. Note that the results are also informative for product aggregation, sufficient statistics, and outside-option shares. These topics are discussed in Supplemental Appendices \ref{subsec:Product-aggregation}, \ref{subsec:Sufficient-statistics}, and \ref{subsec:Outside-option-shares}.

\subsubsection{Welfare loss from tax, subsidies, and market power\label{subsec:Welfare-loss}}

In the partial-equilibrium model of continuous demand with quasi-linear utility and no income effect, it is well known that excise taxes, subsidies, and market power each induce welfare losses. Here, we examine whether the same properties hold, based on the consumer welfare formulas derived above. Understanding these properties is important not only for theoretical analysis but also for interpreting empirical results. Proposition \ref{prop:welfare_loss} shows this statement.
\begin{prop}
\label{prop:welfare_loss}(Welfare loss) Let $\mathcal{J}\subset\mathcal{A}$ be the set of products, and let $\Delta PS$ and $\Delta GS$ be the changes in producer and government surplus respectively. Then, the following statements hold.

(a). (Taxes) If an excise tax is introduced and $\Delta p_{k}\geq0\ \forall k\in\mathcal{A}$ holds, then $EV+\sum_{k\in\mathcal{J}}\Delta p_{k}\cdot q_{k}\left(p^{\prime}\right)\leq0$ holds. Under perfect competition and constant marginal cost, $EV+\Delta GS\leq0$ holds. Under perfect competition and nondecreasing marginal cost, $EV+\Delta PS+\Delta GS\leq0$\textup{ holds if $\Delta q_{k}\leq0\ \forall k\in\mathcal{J}$.}

(b). (Subsidies) If a product subsidy is introduced and $\Delta p_{k}\geq0\ \forall k\in\mathcal{J}$ holds, $\Delta p_{k}\leq0\ \forall k\in\mathcal{J}$, $CV+\sum_{k\in\mathcal{J}}\Delta p_{k}\cdot q_{k}\left(p^{\prime}\right)\leq0$ holds. Under perfect competition and constant marginal cost function, $CV+\Delta GS\leq0$ holds. Under perfect competition and nondecreasing marginal cost, $CV+\Delta PS+\Delta GS\leq0$\textup{ holds if $\Delta q_{k}\geq0\ \forall k\in\mathcal{J}$.}

(c). (Market power) Suppose that $\Delta p_{k}\geq0\ \forall k\in\mathcal{J}$ holds due to the exercise of market power. Then, $EV+\Delta PS\leq0$ holds under constant marginal cost. More generally, if the marginal cost function is nondecreasing, $EV+\Delta PS\leq0$ holds if $\Delta q_{k}\leq0\ \forall k\in\mathcal{J}$.
\end{prop}
Note that, if we alternatively use different consumer welfare measures, these properties may fail to hold, particularly when the nonlinearity is substantial. When quasi-linearity holds, CV and EV coincide, and the properties hold regardless of which consumer-welfare measure is employed.

\subsubsection{Second-order approximation}
\begin{prop}
\label{prop:second_order_approx}Let $\widehat{\mathcal{A}}$ be the set of alternatives with price changes. Suppose $q_{k}$ is twice continuously differentiable. Then:

(a). If $\Delta p_{k}\geq0\ \forall k\in\mathcal{A}$, 

\[
EV=-\sum_{k\in\widehat{\mathcal{A}}}\Delta p_{k}\cdot q_{k}-\sum_{j,k\in\widehat{\mathcal{A}}}\left[\frac{1}{2}\left(\Delta p_{k}\right)^{2}-\frac{1}{2}\left(\max\left\{ -\Delta p_{j}+\Delta p_{k},0\right\} \right)^{2}\right]\frac{\partial q_{k}}{\partial p_{j}}+o\left(\left\Vert \Delta p\right\Vert ^{2}\right)
\]

(b). If $\Delta p_{k}\leq0\ \forall k\in\mathcal{A}$,

\[
CV=-\sum_{k\in\widehat{\mathcal{A}}}\Delta p_{k}\cdot q_{k}-\sum_{j,k\in\widehat{\mathcal{A}}}\left[\frac{1}{2}\left(\Delta p_{j}\right)^{2}-\frac{1}{2}\left(\max\left\{ -\Delta p_{j}+\Delta p_{k},0\right\} \right)^{2}\right]\frac{\partial q_{k}}{\partial p_{j}}+o\left(\left\Vert \Delta p\right\Vert ^{2}\right)
\]

(c). If the utility function is quasi-linear, 

\[
EV=CV=\Delta CS=-\sum_{k\in\widehat{\mathcal{A}}}\Delta p_{k}\cdot\left(q_{k}+\frac{1}{2}\Delta q_{k}\right)+o\left(\left\Vert \Delta p\right\Vert ^{2}\right)
\]

(d). (Aggregation) Suppose $\Delta p_{k}=\tau\ \forall k\in\widehat{\mathcal{A}}$. Define $Q_{\widehat{\mathcal{A}}}\equiv\sum_{k\in\widehat{\mathcal{A}}}q_{k}$.

If $\tau>0$, 

\[
EV=-\int_{0}^{\tau}Q_{\widehat{\mathcal{A}}}\left(\left\{ p_{j}+a\right\} _{j\in\mathcal{\widehat{A}}},p_{-\widehat{\mathcal{A}}}\right)da=-\tau\cdot\left(Q_{\widehat{\mathcal{A}}}+\frac{1}{2}\Delta Q_{\widehat{\mathcal{A}}}\right)+o\left(\tau^{2}\right)
\]

If $\tau<0$, 

\[
CV=\int_{0}^{-\tau}Q_{\widehat{\mathcal{A}}}\left(\left\{ p_{j}+\tau+a\right\} _{j\in\mathcal{\widehat{A}}},p_{-\widehat{\mathcal{A}}}\right)da=-\tau\cdot\left(Q_{\widehat{\mathcal{A}}}+\frac{1}{2}\Delta Q_{\widehat{\mathcal{A}}}\right)+o\left(\tau^{2}\right)
\]

\end{prop}
These results suggest that, when not accounting for supply-side responses, the first-order derivatives of the demand functions are the key parameters for computing the consumer welfare changes, at least when price changes are small. In the case of price changes induced by oligopolistic firms’ strategic incentives, it is well known that the second-order derivatives of the demand functions also play an important role as determinants (cf. \citet{weyl2013pass}). Consequently, Consequently, when supply\nobreakdash-side responses are incorporated, evaluating the second-order derivatives of the demand functions becomes important for obtaining precise welfare assessments.

Note that, in non-quasi-linear utility models, the representations in parts (a) and (b) generally do not coincide with the ``rule-of-half'' formula in part (c). Although the rule-of-half formula has been widely applied in cost-benefit analysis and used for policy evaluation (cf. \citet{karlstrom2014appraisal}), its value may not coincide with the second-order approximation of theoretically grounded consumer welfare when the demand function is derived from a non-quasi-linear utility specification.\footnote{If the values of $\Delta p_{j}$ are identical across all the alternatives with price changes, then EV under a price increase and CV under a price decrease coincide with the rule-of-half formula up to second order.}

Finally, the formula in part (d) suggests that, by appropriately choosing consumer welfare measures, changes in consumer welfare can be evaluated using the change in consumer surplus as if there were only a single product in the market, provided that the price changes are common across all affected products.

This result is also informative for empirical studies that aggregate products. In empirical applications, multiple products are often grouped into a single product category. For example, \citet{amiti2019impact} evaluates the welfare consequences of tariffs by treating each HTS10--country-level market in U.S. customs data as containing a single homogeneous good. In reality, however, even at the HTS10--country level, markets typically contain several heterogeneous products, and such an approach may ignore substitution patterns among them. Formula (d) indicates that this heuristic approach can nonetheless yield valid measures of consumer-welfare changes when appropriate welfare measures are chosen, even in discrete choice models with non-quasi-linear utility and income effects. Supplemental Appendix \ref{subsec:Product-aggregation} provides a detailed discussion of the precise conditions required for this result.

\subsection{Alternative welfare measure\label{subsec:Alternative-welfare-measure}}

The discussions in Section \ref{subsec:CV_EV_CS} suggest that, in settings where some product prices increase while others decrease (e.g., feebate policies in automobile markets), both EV and CV suffer from non\nobreakdash-identification problems arising from the lack of outside\nobreakdash-option price variation. In addition, widely used CV and EV measures are subject to the Scitovsky reversal, in which two distinct situations may each appear to dominate the other in terms of social welfare (cf. \citet{mas1995microeconomic}). Hence, we consider alternative welfare measures that avoid these issues by relying on money\nobreakdash-metric utility functions.

First, by taking a ``base price'' $p^{*}\equiv\left\{ p_{j}^{*}\right\} _{j\in\mathcal{A}}$, we define the money-metric utility function $\widetilde{y}\left(p;p^{*},y,\eta\right)$ satisfying the following condition:\footnote{Choosing an appropriate base price is generally required when defining money-metric utility functions. Note that \citet{bhattacharya2026incorporating} considers a money-metric utility function whose baseline prices are set to infinity for all alternatives except the outside option.}

\begin{eqnarray*}
\max_{j\in\mathcal{A}}U_{j}\left(\widetilde{y}\left(p;p^{*},y,\eta\right)-p_{j}^{*},\eta\right) & = & \max_{j\in\mathcal{A}}U_{j}\left(y-p_{j},\eta\right)
\end{eqnarray*}

Note that the definition of CV for the price change from $p$ to $p^{*}$ implies $\max_{j\in\mathcal{A}}U_{j}\left(y-p_{j},\eta\right)=\max_{j\in\mathcal{A}}U_{j}\left(y-cv\left(p\rightarrow p^{*},y,\eta\right)-p_{j}^{*},\eta\right)$, and therefore

\begin{eqnarray*}
\widetilde{y}\left(p;p^{*},y,\eta\right) & = & y-cv\left(p\rightarrow p^{*},y,\eta\right).
\end{eqnarray*}

Then, the aggregate consumer welfare can be given by:\footnote{The current discussion assumes a homogeneous welfare weight that does not vary with consumers’ heterogeneous income levels.}

\begin{eqnarray*}
\mathcal{W}\left(p;p^{*}\right) & \equiv & \int\widetilde{y}\left(p;p^{*},y,\eta\right)d\nu\left(y,\eta\right)
\end{eqnarray*}

Consumer welfare change due to the price change from $p$ to $p^{\prime}$ is:

\begin{eqnarray*}
\Delta\mathcal{W}\left(p\rightarrow p^{\prime};p^{*}\right) & = & \mathcal{W}\left(p^{\prime};p^{*}\right)-\mathcal{W}\left(p;p^{*}\right)\\
 & = & \int\widetilde{y}\left(p^{\prime};p^{*},y,\eta\right)d\nu\left(y,\eta\right)-\int\widetilde{y}\left(p;p^{*},y,\eta\right)d\nu\left(y,\eta\right)\\
 & = & \int\left[y-cv\left(p^{\prime}\rightarrow p^{*},y,\eta\right)\right]d\nu\left(y,\eta\right)-\int\left[y-cv\left(p\rightarrow p^{*},y,\eta\right)\right]d\nu\left(y,\eta\right)\\
 & = & \int cv\left(p\rightarrow p^{*},y,\eta\right)d\nu\left(y,\eta\right)-\int cv\left(p^{\prime}\rightarrow p^{*},y,\eta\right)d\nu\left(y,\eta\right)\\
 & = & CV\left(p\rightarrow p^{*}\right)-CV\left(p^{\prime}\rightarrow p^{*}\right)
\end{eqnarray*}

This suggests that, if the baseline price $p^{*}$ is lower than both $p$ and $p^{\prime}$ $\left(p,p^{\prime}>p^{*}\right)$, we can compute the consumer welfare change without suffering from the non-identification problem related to outside-option price changes.

\section{Quasi-linear utility specification as an approximation\label{sec:Quasi-linear-utility-approximation}}

The discussions in Section \ref{subsec:Quasi-linear-utility} indicate that the quasi-linearity assumption plays a crucial role in obtaining simpler results. In the logit model, for example, changes in consumer welfare can be computed using the simple log-sum formula, and quasi-linear utility has been adopted in most empirical applications.\footnote{Even studies proposing nonparametric demand estimation methods typically maintain quasi-linearity to preserve analytical tractability (\citet{tebaldi2023nonparametric}).} This naturally raises the question: under what conditions does quasi-linear-utility-based welfare analysis yield valid outcomes?

Although quasi-linear utility has been widely used in the literature due to its simplicity, formal justification---beyond the conventional “small expenditure product category” argument---has, to our knowledge, not been provided in the context of discrete choice models. We therefore examine this question in the following discussion.

Here, we assume that $U_{j}\left(y-p_{j},\eta\right)$ is twice continuously differentiable with respect to $y-p_{j}$ for all $j\in\mathcal{A}$. Let $\overline{p_{j}}$ be an arbitrary price level in the domain of the price of alternative $j\in\mathcal{A}$. Then, by Taylor's theorem, the following holds:

\begin{eqnarray*}
U_{j}\left(y-p_{j},\eta\right) & = & U_{j}\left(y-\overline{p_{j}},\eta\right)+\left(\nabla_{1}U_{j}\left(y-\overline{p_{j}},\eta\right)\right)\left(-p_{j}+\overline{p_{j}}\right)+o\left(\left|-p_{j}+\overline{p_{j}}\right|\right)
\end{eqnarray*}

If we define $\alpha_{j}\left(y,\eta\right)\equiv\nabla_{1}U_{j}\left(y-\overline{p_{j}},\eta\right)$ and $b_{j}\left(y,\eta\right)\equiv U_{j}\left(y-\overline{p_{j}},\eta\right)+\left(\nabla_{1}U_{j}\left(y-\overline{p_{j}},\eta\right)\right)\overline{p_{j}}$,

\begin{eqnarray}
U_{j}\left(y-p_{j},\eta\right) & = & -\alpha_{j}\left(y,\eta\right)p_{j}+b_{j}\left(y,\eta\right)+o\left(\left|-p_{j}+\overline{p_{j}}\right|\right)\label{eq:U_j_linear_approx}
\end{eqnarray}
holds. Consequently, quasi-linearity of the utility function (cf. Definition \ref{def:quasi-linear}) approximately holds if $\left\{ \alpha_{j}\left(y,\eta\right)\right\} _{j\in\mathcal{A}}$ takes similar values across $j$ and $o\left(\left|-p_{j}+\overline{p_{j}}\right|\right)$ is negligible. 

If the price domain of all alternatives is sufficiently narrow, and if we take a common $\overline{p}$ with $\overline{p_{j}}=\overline{p}$ such that $-p_{j}+\overline{p_{j}}$ remains small, then $\alpha_{j}\left(y,\eta\right)$ will take values that are generally close to one another---unless the marginal utility of income differs across alternatives. A narrow price domain for all alternatives implies that inside-good prices are low, which aligns with the conventional “small-expenditure” justification for adopting a quasi\nobreakdash-linear utility specification. It is worth noting that the marginal utility of income, the marginal utility of income, $\alpha_{j}\left(y,\eta\right)\equiv\nabla_{1}U_{j}\left(y-\overline{p_{j}},\eta\right)$, can still vary across products even when $\overline{p_{j}}$ is common for all $j\in\mathcal{A}$, particularly in settings where consumption of the outside good and the purchased product are complementary.\footnote{Such a case is closely related to product-dependent price coefficient models that have been applied in some empirical studies and are discussed in Supplemental Appendix \ref{subsec:Product-dependent-price-coefficient}.}

\subsubsection*{Partial quasi-linearity}

In real markets, many products---such as consumer durables---are expensive. Moreover, although the quasi-linear specification assumes a common marginal utility of income across products, the marginal utility of income may in practice depend on whether the consumer purchases a good, owing to potential complementarity between inside-good consumption and outside-good consumption.

Despite these concerns, we show below that standard quasi-linear-utility-based welfare analysis remains largely valid even for expensive products under certain conditions. To formalize this idea, we introduce the concept of partial quasi-linearity.

We consider here a setting in which a no-purchase (outside) option is available. Partial quasi-linearity is a generalization of the standard quasi-linearity assumption that is newly introduced in this study, and it is defined as follows.
\begin{defn}
\label{def:partially-quasi-linear}(Partial quasi-linearity) Suppose that the outside option $j=0$ is in the choice set. The utility function $\left\{ U_{j}\left(y-p_{j},\eta\right)\right\} _{j\in\mathcal{A}}$ is partially quasi-linear, if there exist $\alpha\left(y,\eta\right)\in\mathbb{R}$ and $b_{j}\left(y,\eta\right)\in\mathbb{R}$ such that $U_{j}\left(y-p_{j},\eta\right)=-\alpha\left(y,\eta\right)p_{j}+b_{j}\left(y,\eta\right)$ for all $j\in\mathcal{A}-\{0\}$.

\medskip{}

Under partial quasi-linearity, no restriction is imposed on the form of $U_{0}\left(y-p_{0},\eta\right)$, and the utility associated with choosing the outside option need not be linear in the outside-good price. Equation (\ref{eq:U_j_linear_approx}) indicates that if the price domain of all inside goods is sufficiently narrow, and if we choose a common $\overline{p}$ such that $-p_{j}+\overline{p_{j}}$ remains small, then the utility function approximately satisfies partial quasi-linearity. Consequently, partial quasi-linearity can hold to a good approximation even when the goods are expensive, provided that the relevant price domain is not too wide. Note that the outside-option utility is typically normalized to zero, and the form of $U_{0}\left(y-p_{0},\eta\right)$ does not matter unless we consider settings in which the outside\nobreakdash-option price on utility itself changes.

Under partial quasi-linearity, we obtain the following statement on consumer welfare.
\end{defn}
\begin{cor}
\label{cor:partially-quasi-linear}Suppose the utility function is partially quasi-linear. Let $\alpha\left(y,\eta\right)$ be the marginal utility of income for a consumer with budget $y$ and preference $\eta$ when choosing inside goods. Then, the following statements hold.

(a). The change in consumer surplus $\Delta CS=-\int_{C:p\rightarrow p^{\prime}}q\left(p\right)\cdot dp$ is path-independent and consequently well-defined, and

\[
\Delta CS=S\left(p^{\prime}\right)-S\left(p\right)
\]
holds, where $S\left(p\right)\equiv\int\frac{1}{\alpha\left(y,\eta\right)}\max_{k\in\mathcal{A}}\left\{ U_{k}\left(y-p_{j},\eta\right)\right\} d\nu\left(y,\eta\right)$ denotes the (scaled) aggregate social surplus function.

(b). If $\Delta p_{k}\geq0\ \forall k\in\mathcal{A}$, then $\Delta CS=EV$.

(c). If $\Delta p_{k}\leq0\ \forall k\in\mathcal{A},$then $\Delta CS=CV$.

(d). Let $\mathcal{W}$ be the aggregate consumer welfare function introduced in Section \ref{subsec:Alternative-welfare-measure}. Then, $\Delta\mathcal{W}\left(p\rightarrow p^{\prime};p^{*}\right)=\Delta CS$ holds for any base price $p^{*}$ such that $p,p^{\prime}\geq p^{*}$.
\end{cor}
The results in Corollary \ref{cor:partially-quasi-linear} directly imply that the welfare loss properties in Proposition \ref{prop:welfare_loss} also hold when using the change in consumer surplus as the consumer welfare change measure. Note that when some alternative prices increase while others decrease, the change in consumer surplus remains well-defined but may not coincide with either CV or EV. Nevertheless, we can show that the change in consumer surplus equals the change in the (aggregate) money-metric utility by selecting any base price lower than both $p$ and $p^{\prime}$, as shown in part (d). This result implies that $\Delta CS=S\left(p^{\prime}\right)-S\left(p\right)$ remains theoretically grounded. 

Relatedly, \citet{willig1976consumer} shows---within a continuous-demand framework with a single price change---that the bias arising from using consumer surplus rather than CV or EV is typically close to zero.\footnote{See also the discussions in Section 3.1 of \citet{mas1995microeconomic} for a related treatment.} The results obtained in the present discrete choice setting share a similar implication: in the single-product case, consumer surplus remains a theoretically sound measure for evaluating small price changes, even when the levels of prices themselves are high.

If multiple inside goods are present and the price domain of these goods is wide, partial quasi\nobreakdash-linearity generally does not hold, even as an approximation.\footnote{A potential problem with quasi\nobreakdash-linear\nobreakdash-utility\nobreakdash-based analysis in markets with a wide price range has been noted in several studies focusing on the logit model (e.g., \citet{bjornerstedt2016does}, \citet{birchall2024estimating}), as price elasticities of demand are essentially linearly increasing with prices. The current discussions suggest that this problem is not limited to logit models.} However, the consumer welfare formulas in Proposition \ref{prop:Aggregate-CV-EV} indicate that counterfactual quantities for large-market-share products play a dominant role in determining changes in consumer welfare, whereas the contribution of small\nobreakdash-market\nobreakdash-share products---particularly those exhibiting weak substitution with high-share products---is relatively minor.\footnote{In some markets, luxury products are sold, but their market shares are typically small, and it is often reasonable to assume limited substitution between luxury goods and main products.} If the prices of large\nobreakdash-market\nobreakdash-share products are concentrated within a narrow range and their demand functions are estimated with reasonable precision, the potential biases arising from the use of quasi\nobreakdash-linear\nobreakdash-based procedures are likely to be limited---at least in terms of aggregate consumer welfare.

\section{Conclusion\label{sec:Conclusion}}

This study has investigated welfare analysis and demand estimation in unit-demand discrete choice models with non-quasi-linear utility. Building on previous studies, it has derived compensating and equivalent variation formulas and discussed their implications, including the relationship with consumer surplus, welfare losses from taxes, subsidies, and market power, and the validity of quasi\nobreakdash-linear utility approximations.

Although recent research has emphasized the importance of flexible demand structures that extend beyond quasi\nobreakdash-linear utility, empirical and theoretical studies incorporating such models remain limited. Further work would be particularly valuable in markets where quasi-linear-type models may not provide valid approximations.

\subsection*{Acknowledgements}

I thank Hiroshi Ohashi, Yuta Toyama, and participants at the 2026 JEMIOW$\times$J-TREE joint workshop for their helpful comments.

\appendix

\section{Proofs\label{sec:Proof}}

\subsection{Distribution of CV and EV (Proof of Proposition \ref{prop:cv_ev_distribution})\label{subsec:Distribution-of-CV-EV-proof}}

First, we show the following statement, which corresponds to \citet{bhattacharya2018empirical}'s Theorem 1. Although we basically follow that paper's proof strategy, we present the proof below to clarify how the dependence on budget $y$ plays a role.
\begin{prop}
\label{prop:ev_cv_distribution_y}(Restatement of \citet{bhattacharya2018empirical}, Theorem 1)\footnote{\citet{capeau2026identifying} derived a similar representation, though assuming independence between income and consumer-specific heterogeneity.}

The following holds:

{\footnotesize
\begin{eqnarray*}
Pr\left(ev\left(y,\eta\right)\leq a|y\right) & = & \sum_{m\in\mathcal{A}}1\left(p_{m}-p_{m}^{\prime}\leq a\right)Pr\left(\left.U_{m}\left(y-\min\left\{ p_{m}^{\prime},p_{m}-a\right\} ,\eta\right)\geq\max_{k\in\mathcal{A}}U_{k}\left(y-\min\left\{ p_{k}^{\prime},p_{k}-a\right\} ,\eta\right)\right|y\right)\\
Pr\left(cv\left(y,\eta\right)\leq a|y\right) & = & \sum_{m\in\mathcal{A}}1\left(p_{m}-p_{m}^{\prime}\leq a\right)Pr\left(\left.U_{m}\left(y-\min\left\{ p_{m},p_{m}^{\prime}+a\right\} ,\eta\right)\geq\max_{k\in\mathcal{A}}U_{k}\left(y-\min\left\{ p_{k},p_{k}^{\prime}+a\right\} ,\eta\right)\right|y\right)
\end{eqnarray*}
}{\footnotesize\par}
\end{prop}
\begin{proof}
\textbf{Equivalent variation:}

First, the equivalent variation $ev\left(y,\eta\right)$ for a consumer with budget $y$ and preference $\eta$ satisfies the following equality by definition:

\begin{eqnarray*}
\max_{k\in\mathcal{A}}U_{k}\left(y-p_{k}^{\prime},\eta\right) & = & \max_{k\in\mathcal{A}}U_{k}\left(y+ev\left(y,\eta\right)-p_{k},\eta\right)
\end{eqnarray*}

As the right-hand side is strictly increasing in $ev\left(y,\eta\right)$, 

\begin{eqnarray*}
 &  & ev\left(y,\eta\right)\leq a\\
 & \Leftrightarrow & \max_{k\in\mathcal{A}}U_{k}\left(y-p_{k}^{\prime},\eta\right)=\max_{k\in\mathcal{A}}U_{k}\left(y+ev\left(y,\eta\right)-p_{k},\eta\right)\leq\max_{k\in\mathcal{A}}U_{k}\left(y+a-p_{k},\eta\right)
\end{eqnarray*}

Then, $Pr\left(ev\left(y,\eta\right)\leq a|y\right)$ satisfies the following: 

\begin{eqnarray}
Pr\left(ev\left(y,\eta\right)\leq a|y\right) & = & Pr\left(\max_{k\in\mathcal{A}}U_{k}\left(y+a-p_{k},\eta\right)\geq\max_{k\in\mathcal{A}}U_{k}\left(y-p_{k}^{\prime},\eta\right)|y\right)\nonumber \\
 & = & Pr\left(\max_{k\in\mathcal{A}}U_{k}\left(y+a-p_{k},\eta\right)\geq\max_{k\in\mathcal{A}}U_{k}\left(\max\left\{ y+a-p_{k},y-p_{k}^{\prime}\right\} ,\eta\right)|y\right)\nonumber \\
 & = & \sum_{m\in\mathcal{A}}Pr\left(U_{m}\left(y+a-p_{k},\eta\right)\geq\max_{k\in\mathcal{A}}U_{k}\left(y-\min\left\{ p_{k}-a,p_{k}^{\prime}\right\} ,\eta\right)|y\right)\label{eq:ev_proof_eq0}
\end{eqnarray}

For $m\in\mathcal{A}$ such that $p_{m}-p_{m}^{\prime}>a$, $y-p_{m}^{\prime}>y+a-p_{m}$ holds. As $U_{m}\left(\cdot,\eta\right)$ is strictly increasing, $U_{m}\left(y-p_{m}^{\prime},\eta\right)>U_{m}\left(y+a-p_{m},\eta\right)$ holds. This implies:

\begin{eqnarray}
 &  & Pr\left(U_{m}\left(y-\left(p_{m}-a\right),\eta\right)\geq\max_{k\in\mathcal{A}}U_{k}\left(y-\min\left\{ p_{k}-a,p_{k}^{\prime}\right\} ,\eta\right)|y\right)\nonumber \\
 & \leq & Pr\left(U_{m}\left(y-\left(p_{m}-a\right),\eta\right)\geq U_{m}\left(y-\min\left\{ p_{m}-a,p_{m}^{\prime}\right\} ,\eta\right)|y\right)\nonumber \\
 & = & 0\text{\ for}\ m\in\mathcal{A}\ \text{s.t. }p_{m}-p_{m}^{\prime}>a\label{eq:ev_proof_eq1}
\end{eqnarray}

In addition, the following holds:

\begin{eqnarray}
p_{m}-p_{m}^{\prime}\leq a & \Leftrightarrow & y+a-p_{m}\geq y-p_{m}^{\prime}\nonumber \\
 & \Leftrightarrow & y+a-p_{m}=y-\min\left\{ p_{m}-a,p_{m}^{\prime}\right\} \label{eq:ev_proof_eq2}
\end{eqnarray}

Then, by (\ref{eq:ev_proof_eq0}),

\begin{eqnarray*}
 &  & Pr\left(ev\left(y,\eta\right)\leq a|y\right)\\
 & = & \sum_{m\in\mathcal{A}}Pr\left(U_{m}\left(y+a-p_{m},\eta\right)\geq\max_{k\in\mathcal{A}}U_{k}\left(y-\min\left\{ p_{k}-a,p_{k}^{\prime}\right\} ,\eta\right)|y\right)\\
 & = & \sum_{m\in\mathcal{A}}1\left(p_{m}-p_{m}^{\prime}\leq a\right)Pr\left(U_{m}\left(y+a-p_{m},\eta\right)\geq\max_{k\in\mathcal{A}}U_{k}\left(y-\min\left\{ p_{k}-a,p_{k}^{\prime}\right\} ,\eta\right)|y\right)+\\
 &  & \sum_{m\in\mathcal{A}}1\left(p_{m}-p_{m}^{\prime}>a\right)Pr\left(U_{m}\left(y+a-p_{m},\eta\right)\geq\max_{k\in\mathcal{A}}U_{k}\left(y-\min\left\{ p_{k}-a,p_{k}^{\prime}\right\} ,\eta\right)|y\right)\\
 & = & \sum_{m\in\mathcal{A}}1\left(p_{m}-p_{m}^{\prime}\leq a\right)Pr\left(U_{m}\left(y+a-p_{m},\eta\right)\geq\max_{k\in\mathcal{A}}U_{k}\left(y-\min\left\{ p_{k}-a,p_{k}^{\prime}\right\} ,\eta\right)|y\right)+0\ \left(\because\text{(\ref{eq:ev_proof_eq1})}\right)\\
 & = & \sum_{m\in\mathcal{A}}1\left(p_{m}-p_{m}^{\prime}\leq a\right)\cdot\\
 &  & \ \ \ Pr\left(U_{m}\left(y-\min\left\{ p_{m}-a,p_{m}^{\prime}\right\} ,\eta\right)\geq\max_{k\in\mathcal{A}}U_{k}\left(y-\min\left\{ p_{k}-a,p_{k}^{\prime}\right\} ,\eta\right)|y\right)\left(\because\text{(\ref{eq:ev_proof_eq2})}\right)
\end{eqnarray*}
\textbf{Compensating variation:}

First, the compensating variation $cv\left(y,\eta\right)$ for consumers with budget $y$ and preference $\eta$ satisfies the following equality by definition:

\begin{eqnarray*}
\max_{k\in\mathcal{A}}U_{k}\left(y-p_{k},\eta\right) & = & \max_{k\in\mathcal{A}}U_{k}\left(y-cv\left(y,\eta\right)-p_{k}^{\prime},\eta\right)
\end{eqnarray*}

As the right-hand side is strictly increasing in $cv\left(y,\eta\right)$, 

\begin{eqnarray*}
 &  & cv\left(y,\eta\right)\leq a\\
 & \Leftrightarrow & \max_{k\in\mathcal{A}}U_{k}\left(y-p_{k},\eta\right)=\max_{k\in\mathcal{A}}U_{k}\left(y-cv\left(y,\eta\right)-p_{k}^{\prime},\eta\right)\geq\max_{k\in\mathcal{A}}U_{k}\left(y-a-p_{k}^{\prime},\eta\right)
\end{eqnarray*}

Then, $Pr\left(cv\left(y,\eta\right)\leq a|y\right)$ satisfies the following: 

\begin{eqnarray}
Pr\left(cv\left(y,\eta\right)\leq a|y\right) & = & Pr\left(\max_{k\in\mathcal{A}}U_{k}\left(y-p_{k},\eta\right)\geq\max_{k\in\mathcal{A}}U_{k}\left(y-a-p_{k}^{\prime},\eta\right)|y\right)\nonumber \\
 & = & Pr\left(\max_{k\in\mathcal{A}}U_{k}\left(y-p_{k},\eta\right)\geq\max_{k\in\mathcal{A}}U_{k}\left(\max\left\{ y-a-p_{k}^{\prime},y-p_{k}\right\} ,\eta\right)|y\right)\nonumber \\
 & = & \sum_{m\in\mathcal{A}}Pr\left(U_{m}\left(y-p_{m},\eta\right)\geq\max_{k\in\mathcal{A}}U_{k}\left(y-\min\left\{ p_{k},p_{k}^{\prime}+a\right\} ,\eta\right)|y\right)\label{eq:cv_proof_eq0}
\end{eqnarray}

For $m\in\mathcal{A}$ such that $p_{m}-p_{m}^{\prime}>a$, $y-p_{m}<y-a-p_{m}^{\prime}$ holds. As $U_{m}\left(\cdot,\eta\right)$ is strictly increasing, $U_{m}\left(y-p_{m},\eta\right)<U_{m}\left(y-a-p_{m}^{\prime},\eta\right)$. This implies:

\begin{eqnarray}
 &  & Pr\left(U_{m}\left(y-p_{m},\eta\right)\geq\max_{k\in\mathcal{A}}U_{k}\left(y-\min\left\{ p_{k},p_{k}^{\prime}+a\right\} ,\eta\right)|y\right)\nonumber \\
 & \leq & Pr\left(U_{m}\left(y-p_{m},\eta\right)\geq U_{m}\left(y-\min\left\{ p_{m},p_{m}^{\prime}+a\right\} ,\eta\right)|y\right)\nonumber \\
 & = & 0\text{\ for}\ m\in\mathcal{A}\ \text{s.t. }p_{m}-p_{m}^{\prime}>a\label{eq:cv_proof_eq1}
\end{eqnarray}

In addition, the following holds:

\begin{eqnarray}
p_{m}-p_{m}^{\prime}\leq a & \Leftrightarrow & y-p_{m}\geq y-a-p_{m}^{\prime}\nonumber \\
 & \Leftrightarrow & y-p_{m}=y-\min\left\{ p_{m},p_{m}^{\prime}+a\right\} \label{eq:cv_proof_eq2}
\end{eqnarray}

Then, by (\ref{eq:cv_proof_eq0}),

\begin{eqnarray*}
 &  & Pr\left(cv\left(y,\eta\right)\leq a|y\right)\\
 & = & \sum_{m\in\mathcal{A}}Pr\left(U_{m}\left(y-p_{m},\eta\right)\geq\max_{k\in\mathcal{A}}U_{k}\left(y-\min\left\{ p_{k},p_{k}^{\prime}+a\right\} ,\eta\right)|y\right)\\
 & = & \sum_{m\in\mathcal{A}}1\left(p_{m}-p_{m}^{\prime}\leq a\right)Pr\left(U_{m}\left(y-p_{m},\eta\right)\geq\max_{k\in\mathcal{A}}U_{k}\left(y-\min\left\{ p_{k},p_{k}^{\prime}+a\right\} ,\eta\right)|y\right)+\\
 &  & \sum_{m\in\mathcal{A}}1\left(p_{m}-p_{m}^{\prime}>a\right)Pr\left(U_{m}\left(y-p_{m},\eta\right)\geq\max_{k\in\mathcal{A}}U_{k}\left(y-\min\left\{ p_{k},p_{k}^{\prime}+a\right\} ,\eta\right)|y\right)\\
 & = & \sum_{m\in\mathcal{A}}1\left(p_{m}-p_{m}^{\prime}\leq a\right)Pr\left(U_{m}\left(y-p_{m},\eta\right)\geq\max_{k\in\mathcal{A}}U_{k}\left(y-\min\left\{ p_{k},p_{k}^{\prime}+a\right\} ,\eta\right)|y\right)+0\ \left(\because\text{(\ref{eq:cv_proof_eq1})}\right)\\
 & = & \sum_{m\in\mathcal{A}}1\left(p_{m}-p_{m}^{\prime}\leq a\right)\cdot\\
 &  & \ \ \ \ Pr\left(U_{m}\left(y-\min\left\{ p_{m},p_{m}^{\prime}+a\right\} ,\eta\right)\geq\max_{k\in\mathcal{A}}U_{k}\left(y-\min\left\{ p_{k},p_{k}^{\prime}+a\right\} ,\eta\right)|y\right)\ \left(\because\text{(\ref{eq:cv_proof_eq2})}\right)
\end{eqnarray*}
Proposition \ref{prop:cv_ev_distribution} then follows immediately by integrating both sides with respect to the marginal distribution of $y$.
\end{proof}

\subsection{Aggregate CV and EV (Proof of Proposition \ref{prop:Aggregate-CV-EV})\label{subsec:Aggregate-CV-and-EV}}

Proposition \ref{prop:Aggregate-CV-EV} directly follows from the following two lemmas: Lemma \ref{lem:expectation-formula} and \ref{lem:cv_ev_bound}.
\begin{lem}
\label{lem:expectation-formula}For any finite-mean random variable $x$,

(a).
\begin{eqnarray*}
E\left[x\right] & = & \int_{0}^{\infty}\left(1-Pr(x\leq a)\right)da-\int_{-\infty}^{0}Pr(x\leq a)da
\end{eqnarray*}

(b). If $x\in[l,u]$ holds with probability 1,

\[
E\left[x\right]=\max\left\{ u,0\right\} -\int_{\min\left\{ l,0\right\} }^{\max\left\{ u,0\right\} }Pr\left(x\leq a\right)da
\]
\end{lem}
\begin{proof}
(a). See \citet{lo2019demystifying}.

(b). Because we assume that $x\in[l,u]$ holds with probability 1, $Pr\left(x>a\right)=0$ holds for $a\geq\max\left\{ u,0\right\} $. This implies:

\begin{eqnarray}
\int_{0}^{\infty}Pr\left(x>a\right)da & = & \int_{0}^{\max\left\{ u,0\right\} }Pr\left(x>a\right)da\label{eq:int_eq_1}
\end{eqnarray}

Similarly, under the assumption that $x\in[l,u]$ with probability 1, $Pr\left(x\leq a\right)=0$ holds for $a<\min\left\{ l,0\right\} $, which yields:

\begin{eqnarray}
\int_{-\infty}^{0}Pr\left(x\leq a\right)da & = & \int_{\min\left\{ l,0\right\} }^{0}Pr\left(x\leq a\right)da\label{eq:int_eq_2}
\end{eqnarray}

Then, the following holds by part (a):

\begin{eqnarray*}
E\left[x\right] & = & \int_{0}^{\infty}\left(1-Pr(x\leq a)\right)da-\int_{-\infty}^{0}Pr(x\leq a)da\\
 & = & \int_{0}^{\infty}Pr(x>a)da-\int_{-\infty}^{0}Pr(x\leq a)da\\
 & = & \int_{0}^{\max\left\{ u,0\right\} }Pr(x>a)da-\int_{\min\left\{ l,0\right\} }^{0}Pr(x\leq a)da\ \left(\because(\ref{eq:int_eq_1}),(\ref{eq:int_eq_2})\right)\\
 & = & \int_{0}^{\max\left\{ u,0\right\} }\left(1-Pr(x\leq a)\right)da-\int_{\min\left\{ l,0\right\} }^{0}Pr(x\leq a)da\ \\
 & = & \max\left\{ u,0\right\} -\int_{\min\left\{ l,0\right\} }^{\max\left\{ u,0\right\} }Pr(x\leq a)da.
\end{eqnarray*}
\end{proof}
\begin{lem}
\label{lem:cv_ev_bound}With probability 1, $cv,ev\in\left[l,u\right]$ holds, where $l\equiv\min_{k\in\mathcal{A}}\left\{ p_{k}-p_{k}^{\prime}\right\} $ and $u\equiv\max_{k\in\mathcal{A}}\left\{ p_{k}-p_{k}^{\prime}\right\} $.
\end{lem}
\begin{proof}
Proposition \ref{prop:cv_ev_distribution} implies

\begin{eqnarray}
Pr\left(ev\leq a\right) & = & \sum_{k\in\mathcal{A}}1\left(p_{k}-p_{k}^{\prime}\leq a\right)\cdot s_{k}\left(\left\{ \min\left\{ p_{j}^{\prime},p_{j}-a\right\} \right\} _{j\in\mathcal{A}}\right)\label{eq:ev_dist_eq}\\
Pr\left(cv\leq a\right) & = & \sum_{k\in\mathcal{A}}1\left(p_{k}-p_{k}^{\prime}\leq a\right)\cdot s_{k}\left(\left\{ \min\left\{ p_{j},p_{j}^{\prime}+a\right\} \right\} _{j\in\mathcal{A}}\right).\label{eq:cv_dist_eq}
\end{eqnarray}
Here, $1\left(p_{k}-p_{k}^{\prime}<a\right)=1$ holds for all $k\in\mathcal{A}$ if $a>\max_{k\in\mathcal{A}}\left\{ p_{k}-p_{k}^{\prime}\right\} $. This implies $Pr\left(ev\leq a\right)=Pr\left(cv\leq a\right)=1$ for $a>\max_{k\in\mathcal{A}}\left\{ p_{k}-p_{k}^{\prime}\right\} $, and thus $cv,ev\leq\max_{k\in\mathcal{A}}\left\{ p_{k}-p_{k}^{\prime}\right\} $ with probability 1.

Next, (\ref{eq:ev_dist_eq}) implies

\begin{eqnarray*}
Pr\left(ev>a\right) & = & 1-Pr\left(ev\leq a\right)\\
 & = & 1-\sum_{k\in\mathcal{A}}1\left(p_{k}-p_{k}^{\prime}\leq a\right)\cdot s_{k}\left(\left\{ \min\left\{ p_{j}^{\prime},p_{j}-a\right\} \right\} _{j\in\mathcal{A}}\right)\\
 & = & \sum_{k\in\mathcal{A}}1\left(p_{k}-p_{k}^{\prime}>a\right)s_{k}\left(\left\{ \min\left\{ p_{j}^{\prime},p_{j}-a\right\} \right\} _{j\in\mathcal{A}}\right).
\end{eqnarray*}
Similarly, $Pr\left(cv>a\right)=\sum_{k\in\mathcal{A}}1\left(p_{k}-p_{k}^{\prime}>a\right)\cdot s_{k}\left(\left\{ \min\left\{ p_{j},p_{j}^{\prime}+a\right\} \right\} _{j\in\mathcal{A}}\right)$ holds. By following a similar argument as for the upper bound, $cv,ev\geq\min_{k\in\mathcal{A}}\left\{ p_{k}-p_{k}^{\prime}\right\} $ holds with probability 1.
\end{proof}

\subsection{Proof of Corollary \ref{cor:EV_CV_monotone_case}}
\begin{proof}
(a). If $\Delta p_{k}\geq0\ \forall k\in\mathcal{A}$, the formula in Proposition \ref{prop:Aggregate-CV-EV} implies:

\begin{eqnarray*}
EV & = & 0\cdot M-\int_{\min_{k\in\mathcal{A}}\left(p_{k}-p_{k}^{\prime}\right)}^{0}\sum_{k\in\mathcal{A}}1\left(p_{k}-p_{k}^{\prime}\leq\widetilde{a}\right)\cdot q_{k}\left(\left\{ \min\left\{ p_{j}-\widetilde{a},p_{j}^{\prime}\right\} \right\} _{j\in\mathcal{A}}\right)d\widetilde{a}\\
 & = & -\int_{\min_{k\in\mathcal{A}}\left(p_{k}-p_{k}^{\prime}\right)}^{0}\sum_{k\in\mathcal{A}}1\left(p_{k}-p_{k}^{\prime}\leq\widetilde{a}\right)\cdot q_{k}\left(\left\{ \min\left\{ p_{j}-\widetilde{a},p_{j}^{\prime}\right\} \right\} _{j\in\mathcal{A}}\right)d\widetilde{a}\\
 & = & \int_{\max_{k\in\mathcal{A}}\left(p_{k}^{\prime}-p_{k}\right)}^{0}\sum_{k\in\mathcal{A}}1\left(p_{k}-p_{k}^{\prime}\leq-a\right)\cdot q_{k}\left(\left\{ \min\left\{ p_{j}+a,p_{j}^{\prime}\right\} \right\} _{j\in\mathcal{A}}\right)da\ \left(\text{Define}\ a=-\widetilde{a}\right)\\
 & = & -\int_{0}^{\max_{k\in\mathcal{A}}\left(p_{k}^{\prime}-p_{k}\right)}\sum_{k\in\mathcal{A}}1\left(p_{k}^{\prime}-p_{k}\geq a\right)\cdot q_{k}\left(\left\{ \min\left\{ p_{j}+a,p_{j}^{\prime}\right\} \right\} _{j\in\mathcal{A}}\right)da
\end{eqnarray*}

(b). If $\Delta p_{k}\leq0\ \forall k\in\mathcal{A}$, the formula in Proposition \ref{prop:Aggregate-CV-EV} implies:

\begin{eqnarray*}
CV & = & \max_{k\in\mathcal{A}}\left(p_{k}-p_{k}^{\prime}\right)\cdot M-\int_{0}^{\max_{k\in\mathcal{A}}\left(p_{k}-p_{k}^{\prime}\right)}\sum_{k\in\mathcal{A}}1\left(p_{k}-p_{k}^{\prime}\leq a\right)\cdot q_{k}\left(\left\{ \min\left\{ p_{j}-a,p_{j}^{\prime}\right\} \right\} _{j\in\mathcal{A}}\right)da\\
 & = & \int_{0}^{\max_{k\in\mathcal{A}}\left(p_{k}-p_{k}^{\prime}\right)}\sum_{k\in\mathcal{A}}\left(1-1\left(p_{k}-p_{k}^{\prime}\leq a\right)\right)\cdot q_{k}\left(\left\{ \min\left\{ p_{j}-a,p_{j}^{\prime}\right\} \right\} _{j\in\mathcal{A}}\right)da\ \left(\because\sum_{k\in\mathcal{A}}q_{k}=M\right)\\
 & = & \int_{0}^{\max_{k\in\mathcal{A}}\left(p_{k}^{\prime}-p_{k}\right)}\sum_{k\in\mathcal{A}}1\left(p_{k}-p_{k}^{\prime}>0\right)\cdot q_{k}\left(\left\{ \min\left\{ p_{j}-a,p_{j}^{\prime}\right\} \right\} _{j\in\mathcal{A}}\right)da\\
 & = & \sum_{k\in\mathcal{A}}\int_{0}^{p_{k}-p_{k}^{\prime}}q_{k}\left(\left\{ \min\left\{ p_{j}+a,p_{j}^{\prime}\right\} \right\} _{j\in\mathcal{A}}\right)da
\end{eqnarray*}
(c). The proof strategy is analogous to those in (a) and (b).

(d). The formulas follow directly from those in (a),(b), and (c).
\end{proof}

\subsection{Quasi-linear utility (Proof of Corollary \ref{cor:quasi-linear})}

To show Corollary \ref{cor:quasi-linear}, we use the following lemma.
\begin{lem}
\label{lem:generalized_WDZ}(Generalization of Williams-Daly-Zachary theorem) Suppose quasi-linearity holds. Then, $q_{j}\left(p\right)=-\frac{\partial S\left(p\right)}{\partial p_{j}}$ holds for all $j\in\mathcal{A}$.
\end{lem}
\begin{proof}
By the definition of the aggregate social surplus function $S\left(p\right)$,

\begin{eqnarray*}
 &  & \frac{\partial S\left(p\right)}{\partial p_{j}}\\
 & = & \frac{\partial}{\partial p_{j}}\int\frac{1}{\alpha\left(y,\eta\right)}\max_{k\in\mathcal{A}}\left\{ U_{k}\left(y-p_{k},\eta\right)\right\} d\nu\left(y,\eta\right)\\
 & = & \int\frac{1}{\alpha\left(y,\eta\right)}\frac{\partial U_{j}\left(y-p_{j},\eta\right)}{\partial p_{j}}\frac{\partial\left[\max_{k\in\mathcal{A}}U_{k}\left(y-p_{k},\eta\right)\right]}{\partial U_{j}\left(y-p_{j},\eta\right)}d\nu\left(y,\eta\right)\\
 & = & \int\frac{-\alpha\left(y,\eta\right)}{\alpha\left(y,\eta\right)}1\left[U_{j}\left(y-p_{j},\eta\right)=\max_{k\in\mathcal{A}}U_{k}\left(y-p_{k},\eta\right)\right]d\nu\left(y,\eta\right)\ \left(\because\frac{\partial U_{j}\left(y-p_{j},\eta\right)}{\partial p_{j}}=-\alpha\left(y,\eta\right)\right)\\
 & = & -q_{j}\left(p\right)
\end{eqnarray*}
\end{proof}

\paragraph*{Path independence of $\Delta CS$: }

Path independence of consumer surplus under quasi-linearity can be shown by:

\begin{eqnarray*}
-\int_{C:p\rightarrow p^{\prime}}q\left(p\right)\cdot dp & = & \int_{C:p\rightarrow p^{\prime}}\nabla_{p}S\left(p\right)\cdot dp\ \left(\because\text{Lemma \ref{lem:generalized_WDZ}}\right)\\
 & = & S\left(p^{\prime}\right)-S\left(p\right)\ \left(\because\text{Gradient theorem}\right)
\end{eqnarray*}

\paragraph*{Proof of $\Delta CS=CV$ }

First, we have:

\begin{eqnarray}
CV & = & UM-\int_{L}^{U}\sum_{k\in\mathcal{A}}1\left(p_{k}-p_{k}^{\prime}\leq a\right)\cdot q_{k}\left(\left\{ \min\left\{ p_{j},p_{j}^{\prime}+a\right\} \right\} _{j\in\mathcal{A}}\right)da\nonumber \\
 & = & \int_{0}^{U}\sum_{k\in\mathcal{A}}\left(1-1\left(p_{k}-p_{k}^{\prime}\leq a\right)\right)\cdot q_{k}\left(\left\{ \min\left\{ p_{j},p_{j}^{\prime}+a\right\} \right\} _{j\in\mathcal{A}}\right)da\nonumber \\
 &  & -\int_{L}^{0}\sum_{k\in\mathcal{A}}\left(1\left(p_{k}-p_{k}^{\prime}\leq a\right)\right)q_{k}\left(\left\{ \min\left\{ p_{j},p_{j}^{\prime}+a\right\} \right\} _{j\in\mathcal{A}}\right)da\ \left(\because M=\sum_{k\in\mathcal{A}}q_{k}\right)\label{eq:quasi-linear-proof-eq1}
\end{eqnarray}

Here, let $\mathcal{A}_{+}\equiv\left\{ k\in\mathcal{A}|\Delta p_{k}\geq0\right\} $, $\mathcal{A}_{-}\equiv\left\{ k\in\mathcal{A}|\Delta p_{k}<0\right\} $, and $p_{+}\equiv\left\{ p_{k}\right\} _{k\in\mathcal{A}_{+}}$, $p_{-}\equiv\left\{ p_{k}\right\} _{k\in\mathcal{A}_{-}}$, $p_{+}^{\prime}\equiv\left\{ p_{k}^{\prime}\right\} _{k\in\mathcal{A}_{+}}$, $p_{-}^{\prime}\equiv\left\{ p_{k}^{\prime}\right\} _{k\in\mathcal{A}_{-}}$. Then, 

\begin{eqnarray}
 &  & \int_{0}^{U}\sum_{k\in\mathcal{A}}\left(1-1\left(p_{k}-p_{k}^{\prime}\leq a\right)\right)\cdot q_{k}\left(\left\{ \min\left\{ p_{j},p_{j}^{\prime}+a\right\} \right\} _{j\in\mathcal{A}}\right)da\nonumber \\
 & = & \int_{0}^{U}\sum_{k\in\mathcal{A}}\left(1\left(p_{k}-p_{k}^{\prime}>a\right)\right)\cdot q_{k}\left(\left\{ \min\left\{ p_{j},p_{j}^{\prime}+a\right\} \right\} _{j\in\mathcal{A}}\right)da\nonumber \\
 & = & \int_{0}^{U}\sum_{k\in\mathcal{A}}\left(1\left(p_{k}-p_{k}^{\prime}>a\right)\right)\cdot q_{k}\left(\left\{ p_{j}\right\} _{j\in\mathcal{A}_{+}},\left\{ \min\left\{ p_{j},p_{j}^{\prime}+a\right\} \right\} _{j\in\mathcal{A}_{-}}\right)da\nonumber \\
 & = & \int_{C_{1}:\left(p_{+},p_{-}^{\prime}\right)\rightarrow\left(p_{+},p_{-}\right)}q\cdot dp\label{eq:quasi-linear-proof-eq2}
\end{eqnarray}
for the path $\ensuremath{C_{1}(a)=\left(\left\{ p_{j}\right\} _{j\in\mathcal{A}_{+}},\left\{ \min\left\{ p_{j},p_{j}^{\prime}+a\right\} \right\} _{j\in\mathcal{A}_{-}}\right)}(\ensuremath{a\in[0,U]}$.

Concerning $q_{k}\left(\left\{ \min\left\{ p_{j},p_{j}^{\prime}+a\right\} \right\} _{j\in\mathcal{A}}\right)$, quasi-linearity of the utility function implies $q_{k}\left(\left\{ \min\left\{ p_{j},p_{j}^{\prime}+a\right\} \right\} _{j\in\mathcal{A}}\right)=q_{k}\left(\left\{ \min\left\{ p_{j}-a,p_{j}^{\prime}\right\} \right\} _{j\in\mathcal{A}}\right)$. Hence, 

\begin{eqnarray}
 &  & -\int_{L}^{0}\sum_{k\in\mathcal{A}}1\left(p_{k}-p_{k}^{\prime}\leq a\right)\cdot q_{k}\left(\left\{ \min\left\{ p_{j},p_{j}^{\prime}+a\right\} \right\} _{j\in\mathcal{A}}\right)da\nonumber \\
 & = & -\int_{L}^{0}\sum_{k\in\mathcal{A}}1\left(p_{k}-p_{k}^{\prime}\leq a\right)\cdot q_{k}\left(\left\{ \min\left\{ p_{j}-a,p_{j}^{\prime}\right\} \right\} _{j\in\mathcal{A}}\right)da\nonumber \\
 & = & -\int_{L}^{0}\sum_{k\in\mathcal{A}}1\left(p_{k}-p_{k}^{\prime}\leq a\right)\cdot q_{k}\left(\left\{ \min\left\{ p_{j}-a,p_{j}^{\prime}\right\} \right\} _{j\in\mathcal{A}_{+}},\left\{ p_{j}^{\prime}\right\} _{j\in\mathcal{A}_{-}}\right)da\nonumber \\
 & = & \int_{-L}^{0}\sum_{k\in\mathcal{A}}1\left(p_{k}-p_{k}^{\prime}\leq-\widetilde{a}\right)\cdot q_{k}\left(\left\{ \min\left\{ p_{j}+\widetilde{a},p_{j}^{\prime}\right\} \right\} _{j\in\mathcal{A}_{+}},\left\{ p_{j}^{\prime}\right\} _{j\in\mathcal{A}_{-}}\right)d\widetilde{a}\ \left(\text{Define\ }\widetilde{a}=-a\right)\nonumber \\
 & = & \int_{C_{2}:\left(p_{+}^{\prime},p_{-}^{\prime}\right)\rightarrow\left(p_{+},p_{-}^{\prime}\right)}q\cdot dp\label{eq:quasi-linear-proof-eq3}
\end{eqnarray}
for the path $\ensuremath{C_{2}(\widetilde{a})=\left(\left\{ \min\left\{ p_{j}+\widetilde{a},p_{j}^{\prime}\right\} \right\} _{j\in\mathcal{A}_{+}},\left\{ p_{j}^{\prime}\right\} _{j\in\mathcal{A}_{-}}\right)}(\ensuremath{\widetilde{a}\in[0,-L]}$.

Consequently, by (\ref{eq:quasi-linear-proof-eq1}), (\ref{eq:quasi-linear-proof-eq2}), and (\ref{eq:quasi-linear-proof-eq3}),

\begin{eqnarray*}
CV & = & \int_{C_{1}:\left(p_{+},p_{-}^{\prime}\right)\rightarrow\left(p_{+},p_{-}\right)}q\cdot dp+\int_{C_{2}:\left(p_{+}^{\prime},p_{-}^{\prime}\right)\rightarrow\left(p_{+},p_{-}^{\prime}\right)}q\cdot dp\\
 & = & \int_{C_{0}:\left(p_{+}^{\prime},p_{-}^{\prime}\right)\rightarrow\left(p_{+},p_{-}^{\prime}\right)\rightarrow\left(p_{+},p_{-}\right)}q\cdot dp\\
 & = & -\int_{C:\left(p_{+},p_{-}\right)\rightarrow\left(p_{+},p_{-}^{\prime}\right)\rightarrow\left(p_{+}^{\prime},p_{-}^{\prime}\right)}q\cdot dp\\
 & = & \Delta CS.
\end{eqnarray*}

\paragraph*{Proof of $CV=EV$}

By the definition of quasi-linear utility $\left(U_{j}\left(y-p_{j},\eta\right)=-\exists\alpha\left(y,\eta\right)p_{j}+\exists b_{j}\left(y,\eta\right)\right)$, consumers’ choices remain unchanged even when all alternative prices shift by the same constant. Hence, $q_{k}\left(\left\{ \min\left\{ p_{j}-a,p_{j}^{\prime}\right\} \right\} _{j\in\mathcal{A}}\right)=q_{k}\left(\left\{ \min\left\{ p_{j},p_{j}^{\prime}+a\right\} \right\} _{j\in\mathcal{A}}\right)$ holds for any $a\in\mathbb{R}$, and consequently $EV=CV$ holds by Proposition \ref{prop:Aggregate-CV-EV}.

\subsection{Welfare loss (Proof of Proposition \ref{prop:welfare_loss})}

To show Proposition \ref{prop:welfare_loss}, we use the following lemma.
\begin{lem}
\label{lem:term_decreasing}Let $\mathcal{C}$ be a subset of $\mathcal{A}$, and let $a\in\mathbb{R}$. Then, $\sum_{k\in\mathcal{C}}q_{k}\left(\left\{ \min\left\{ p_{j}+a,p_{j}^{\prime}\right\} \right\} _{j\in\mathcal{C}},p_{-j}\right)$ is decreasing with respect to $a$.
\end{lem}
\begin{proof}
First, the following holds:
\begin{eqnarray*}
 &  & \sum_{k\in\mathcal{C}}q_{k}\left(\left\{ \min\left\{ p_{j}+a,p_{j}^{\prime}\right\} \right\} _{j\in\mathcal{C}},p_{-\mathcal{C}}\right)\\
 & = & \int1\left[\exists j\in\mathcal{C}\ s.t.\ U_{j}\left(y-\min\left\{ p_{j}+a,p_{j}^{\prime}\right\} ,\eta\right)>U_{k}\left(y-p_{k},\eta\right)\ \forall k\in\mathcal{A}-\mathcal{C}\right]dF(\eta,y)
\end{eqnarray*}

Under the assumption that $U_{j}\left(\cdot,\eta\right)$ is increasing, this term is decreasing with respect to $a\in\mathbb{R}$.
\end{proof}

\subsubsection*{Proof of Proposition \ref{prop:welfare_loss}}
\begin{proof}
(a). Let $\mathcal{C}\equiv\left\{ k\in\mathcal{A}|\Delta p_{k}\geq0\right\} $. Then, 

\[
q_{k}\left(\left\{ \min\left\{ p_{j}+a,p_{j}^{\prime}\right\} \right\} _{j\in\mathcal{A}}\right)=q_{k}\left(\left\{ \min\left\{ p_{j}+a,p_{j}^{\prime}\right\} \right\} _{j\in\mathcal{C}},\left\{ p_{k}^{\prime}\right\} _{k\in\mathcal{A}-\mathcal{C}}\right)
\]
holds for $a\geq0$. This implies:

\begin{eqnarray}
 &  & EV+\sum_{k\in\mathcal{J}}\Delta p_{k}\cdot q_{k}\left(p^{\prime}\right)\nonumber \\
 & = & \sum_{k\in\mathcal{J}}\left[-\int_{0}^{\Delta p_{k}}q_{k}\left(\left\{ \min\left\{ p_{j}+a,p_{j}^{\prime}\right\} \right\} _{j\in\mathcal{A}}\right)da+\Delta p_{k}\cdot q_{k}\left(p^{\prime}\right)\right]\ \left(\because\text{Corollary\ \ref{cor:EV_CV_monotone_case}}\right)\nonumber \\
 & = & -\sum_{k\in\mathcal{J}}\int_{0}^{\Delta p_{k}}\left[q_{k}\left(\left\{ \min\left\{ p_{j}+a,p_{j}^{\prime}\right\} \right\} _{j\in\mathcal{C}},\left\{ p_{m}^{\prime}\right\} _{m\in\mathcal{A}-\mathcal{C}}\right)-\right.\nonumber \\
 &  & \left.\ \ \ \ \ \ \ \ \ \ q_{k}\left(\left\{ \min\left\{ p_{j}+\Delta p_{j},p_{j}^{\prime}\right\} \right\} _{j\in\mathcal{C}},\left\{ p_{k}^{\prime}\right\} _{m\in\mathcal{A}-\mathcal{C}}\right)\right]da\nonumber \\
 & \leq & 0\left(\because\text{Lemma}\ \ref{lem:term_decreasing}\right)\label{eq:EV_tax_rev_temp}
\end{eqnarray}

Then, letting $\tau_{k}$ denote the per-unit excise tax on product $k$,

\begin{eqnarray*}
 &  & EV+\Delta GS+\Delta PS\\
 & = & EV+\sum_{k\in\mathcal{J}}\left[\tau_{k}q_{k}\left(p^{\prime}\right)+\int_{0}^{q_{k}\left(p^{\prime}\right)}\left(p_{k}^{\prime}-\tau_{k}-mc_{k}\left(\widetilde{q_{k}}\right)\right)d\widetilde{q_{k}}-\int_{0}^{q_{k}\left(p\right)}\left(p_{k}-mc_{k}\left(\widetilde{q_{k}}\right)\right)d\widetilde{q_{k}}\right]\\
 & = & \left(EV+\sum_{k\in\mathcal{J}}\left[\Delta p_{k}\cdot q_{k}\left(p^{\prime}\right)\right]\right)+\sum_{k\in\mathcal{J}}\left[\int_{q_{k}\left(p\right)}^{q_{k}\left(p^{\prime}\right)}\left(p_{k}-mc_{k}\left(\widetilde{q_{k}}\right)\right)d\widetilde{q_{k}}\right]
\end{eqnarray*}

Under perfect competition and constant marginal cost assumption, the second term is equal to 0 (and $\Delta PS=0$), so $EV+\Delta GS+\Delta PS\leq0$ holds.

If the marginal cost function is nondecreasing, $p_{k}-mc_{k}\left(\widetilde{q_{k}}\right)\geq0$ holds for $\widetilde{q_{k}}\in\left[q_{k}\left(p^{\prime}\right),q_{k}\left(p\right)\right]$, by $p_{k}=mc_{k}\left(q_{k}\left(p\right)\right)$ (the perfect competition condition). Then, $\int_{q_{k}\left(p\right)}^{q_{k}\left(p^{\prime}\right)}\left(p_{k}-mc_{k}\left(\widetilde{q_{k}}\right)\right)d\widetilde{q_{k}}\leq0$ holds by $q_{k}\left(p^{\prime}\right)\leq q_{k}\left(p\right)$. Using Eq. (\ref{eq:EV_tax_rev_temp}), we obtain $EV+\Delta GS+\Delta PS\leq0$. 

(b). Let $\mathcal{C}\equiv\left\{ k\in\mathcal{A}|\Delta p_{k}\leq0\right\} $. Then, 
\begin{eqnarray*}
q_{k}\left(\left\{ \min\left\{ p_{j},p_{j}^{\prime}+a\right\} \right\} _{j\in\mathcal{A}}\right) & = & q_{k}\left(\left\{ \min\left\{ p_{j},p_{j}^{\prime}+a\right\} \right\} _{j\in\mathcal{C}},\left\{ p_{k}\right\} _{k\in\mathcal{A}-\mathcal{C}}\right)
\end{eqnarray*}
holds for $a\geq0$. Consequently, 

\begin{eqnarray}
 &  & CV+\sum_{k\in\mathcal{J}}\Delta p_{k}\cdot q_{k}\left(p^{\prime}\right)\nonumber \\
 & = & \sum_{k\in\mathcal{J}}\left[\int_{0}^{-\Delta p_{k}}q_{k}\left(\left\{ \min\left\{ p_{j},p_{j}^{\prime}+a\right\} \right\} _{j\in\mathcal{A}}\right)da+\Delta p_{k}\cdot q_{k}\left(p^{\prime}\right)\right]\ \left(\because\text{Corollary\ \ref{cor:EV_CV_monotone_case}}\right)\nonumber \\
 & = & \sum_{k\in\mathcal{J}}\left[\int_{0}^{-\Delta p_{k}}\left[q_{k}\left(\left\{ \min\left\{ p_{j},p_{j}^{\prime}+a\right\} \right\} _{j\in\mathcal{C}},\left\{ p_{m}^{\prime}\right\} _{m\in\mathcal{A}-\mathcal{C}}\right)-q_{k}\left(\left\{ p_{j}^{\prime}\right\} _{j\in\mathcal{C}},\left\{ p_{k}^{\prime}\right\} _{m\in\mathcal{A}-\mathcal{C}}\right)\right]da\right]\nonumber \\
 & \leq & 0\left(\because\text{Lemma}\ \ref{lem:term_decreasing}\right)\label{eq:CV_subsidy_rev_temp}
\end{eqnarray}
In addition, letting $-\tau_{k}$ denote the per-unit subsidy on product $k$,

\begin{eqnarray*}
 &  & CV+\Delta GS+\Delta PS\\
 & = & CV+\sum_{k\in\mathcal{J}}\left[\tau_{k}q_{k}\left(p^{\prime}\right)+\int_{0}^{q_{k}\left(p^{\prime}\right)}\left(p_{k}^{\prime}-\tau_{k}-mc_{k}\left(\widetilde{q_{k}}\right)\right)d\widetilde{q_{k}}-\int_{0}^{q_{k}\left(p\right)}\left(p_{k}-mc_{k}\left(\widetilde{q_{k}}\right)\right)d\widetilde{q_{k}}\right]\\
 & = & \left(CV+\sum_{k\in\mathcal{J}}\left[\Delta p_{k}\cdot q_{k}\left(p^{\prime}\right)\right]\right)+\sum_{k\in\mathcal{J}}\left[\int_{q_{k}\left(p\right)}^{q_{k}\left(p^{\prime}\right)}\left(p_{k}-mc_{k}\left(\widetilde{q_{k}}\right)\right)d\widetilde{q_{k}}\right]
\end{eqnarray*}

Under perfect competition and constant marginal costs, the second term disappears (and $\Delta PS=0$), so $CV+\Delta GS+\Delta PS\leq0$ holds.

If the marginal cost function is nondecreasing, $p_{k}-mc_{k}\left(\widetilde{q_{k}}\right)\leq0$ holds for $\widetilde{q_{k}}\in\left[q_{k}\left(p\right),q_{k}\left(p^{\prime}\right)\right]$, by $p_{k}=mc_{k}\left(q_{k}\left(p\right)\right)$ (the perfect competition condition) and the nondecreasing marginal cost assumption. Then, $\int_{q_{k}\left(p\right)}^{q_{k}\left(p^{\prime}\right)}\left(p_{k}-mc_{k}\left(\widetilde{q_{k}}\right)\right)d\widetilde{q_{k}}\leq0$ holds when $q_{k}\left(p\right)\leq q_{k}\left(p^{\prime}\right)$. Using (\ref{eq:CV_subsidy_rev_temp}), we obtain $CV+\Delta GS+\Delta PS\leq0$. 

(c). First, we can derive:

\begin{eqnarray*}
EV+\Delta PS & = & \sum_{k\in\mathcal{J}}\left[-\int_{0}^{\Delta p_{k}}q_{k}\left(\left\{ \min\left\{ p_{j}+a,p_{j}^{\prime}\right\} \right\} _{j}\right)da\right.\\
 &  & \ \ \ \left.+\int_{0}^{q_{k}\left(p^{\prime}\right)}\left(p_{k}^{\prime}-mc_{k}\left(\widetilde{q_{k}}\right)\right)d\widetilde{q_{k}}-\int_{0}^{q_{k}\left(p\right)}\left(p_{k}-mc_{k}\left(\widetilde{q_{k}}\right)\right)d\widetilde{q_{k}}\right]\\
 & = & \sum_{k\in\mathcal{J}}\left[-\int_{0}^{\Delta p_{k}}q_{k}\left(\left\{ \min\left\{ p_{j}+a,p_{j}^{\prime}\right\} \right\} _{j}\right)da+\Delta p_{k}\cdot q_{k}\left(p^{\prime}\right)\right]+\\
 &  & \sum_{k\in\mathcal{J}}\left[p_{k}\cdot\Delta q_{k}-\int_{q_{k}\left(p\right)}^{q_{k}\left(p^{\prime}\right)}\left(p_{k}-mc_{k}\left(\widetilde{q_{k}}\right)\right)d\widetilde{q_{k}}\right]\\
 & = & \sum_{k\in\mathcal{J}}\left[-\int_{0}^{\Delta p_{k}}q_{k}\left(\left\{ \min\left\{ p_{j}+a,p_{j}^{\prime}\right\} \right\} _{j}\right)da+\Delta p_{k}\cdot q_{k}\left(p^{\prime}\right)\right]+\\
 &  & \sum_{k\in\mathcal{J}}\int_{q_{k}\left(p\right)}^{q_{k}\left(p^{\prime}\right)}\left(p_{k}-mc_{k}\left(\widetilde{q_{k}}\right)\right)d\widetilde{q_{k}}
\end{eqnarray*}

By the discussion in Proposition \ref{prop:welfare_loss} (a), $\sum_{k\in\mathcal{\mathcal{J}}}\left[-\int_{0}^{\Delta p_{k}}q_{k}\left(\left\{ \min\left\{ p_{j}+a,p_{j}^{\prime}\right\} \right\} _{j}\right)da+\Delta p_{k}\cdot q_{k}\left(p^{\prime}\right)\right]\leq0$ holds. In addition, under the exercise of market power, $p_{k}-mc_{k}\left(\widetilde{q_{k}}\right)\geq0$ holds, and $\sum_{k\in\mathcal{A}}\int_{q_{k}\left(p\right)}^{q_{k}\left(p^{\prime}\right)}\left(p_{k}-mc_{k}\left(\widetilde{q_{k}}\right)\right)d\widetilde{q_{k}}\leq0$ holds by $q_{k}\left(p^{\prime}\right)\leq q_{k}\left(p\right)\ \forall k\in\mathcal{J}$.
\end{proof}

\subsection{Second-order approximation (Proof of Proposition \ref{prop:second_order_approx})}
\begin{proof}
(a). For $a\in\left[0,\Delta p_{k}\right]$, the following holds by Taylor's theorem:

\begin{eqnarray*}
q_{k}\left(\left\{ \min\left\{ p_{j}+a.p_{j}^{\prime}\right\} \right\} _{j\in\mathcal{A}}\right) & = & q_{k}\left(p\right)+\sum_{j\in\widehat{\mathcal{A}}}\frac{\partial q_{k}}{\partial p_{j}}\left(p\right)\cdot\min\left\{ a,\Delta p_{j}\right\} +o\left(\left\Vert \Delta p\right\Vert \right)
\end{eqnarray*}

Then,

\begin{eqnarray*}
 &  & \int_{0}^{\Delta p_{k}}q_{k}\left(\left\{ \min\left\{ p_{j}+a,p_{j}^{\prime}\right\} \right\} _{j\in\mathcal{A}}\right)da\\
 & = & \int_{0}^{\Delta p_{k}}\left[q_{k}\left(p\right)+\sum_{j\in\widehat{\mathcal{A}}}\frac{\partial q_{k}}{\partial p_{j}}\left(p\right)\cdot\min\left\{ a,\Delta p_{j}\right\} +o\left(\left\Vert \Delta p\right\Vert \right)\right]da\\
 & = & \left(\Delta p_{k}\right)\cdot q_{k}\left(p\right)+\sum_{j\in\widehat{\mathcal{A}}}\frac{\partial q_{k}}{\partial p_{j}}\left(p\right)\int_{0}^{\Delta p_{k}}\left(\min\left\{ a,\Delta p_{j}\right\} \right)da+o\left(\left\Vert \Delta p\right\Vert ^{2}\right)
\end{eqnarray*}

Here, 

\begin{eqnarray*}
\int_{0}^{\Delta p_{k}}\left(\min\left\{ a,\Delta p_{j}\right\} \right)da & = & \begin{cases}
\int_{0}^{\Delta p_{j}}ada+\int_{\Delta p_{j}}^{\Delta p_{k}}\left(\Delta p_{j}\right)da & \text{if\ }0\leq\Delta p_{j}\leq\Delta p_{k}\\
\int_{0}^{\Delta p_{k}}ada & \text{if}\ 0\leq\Delta p_{k}\leq\Delta p_{j}
\end{cases}\\
 & = & \begin{cases}
-\frac{1}{2}\left(\Delta p_{j}\right)^{2}+\left(\Delta p_{k}\right)\left(\Delta p_{j}\right) & \text{if\ }0\leq\Delta p_{j}\leq\Delta p_{k}\\
\frac{1}{2}\left(\Delta p_{k}\right)^{2} & \text{if}\ 0\leq\Delta p_{k}\leq\Delta p_{j}
\end{cases}\\
 & = & \frac{1}{2}\left(\Delta p_{k}\right)^{2}-\frac{1}{2}\left(\max\left\{ -\Delta p_{j}+\Delta p_{k},0\right\} \right)^{2}
\end{eqnarray*}

Hence, we obtain:

\begin{eqnarray*}
EV & = & -\sum_{k\in\widehat{\mathcal{A}}}\int_{0}^{\Delta p_{k}}q_{k}\left(\left\{ \min\left\{ p_{j}+a,p_{j}^{\prime}\right\} \right\} _{j\in\mathcal{A}}\right)da\ \left(\because\text{Corollary\ \ref{cor:EV_CV_monotone_case}(a)}\right)\\
 & = & -\sum_{k\in\widehat{\mathcal{A}}}\Delta p_{k}\cdot q_{k}-\sum_{j,k\in\widehat{\mathcal{A}}}\left[\frac{1}{2}\left(\Delta p_{k}\right)^{2}-\frac{1}{2}\left(\max\left\{ -\Delta p_{j}+\Delta p_{k},0\right\} \right)^{2}\right]\frac{\partial q_{k}}{\partial p_{j}}+o\left(\left\Vert \Delta p\right\Vert ^{2}\right)
\end{eqnarray*}

(b). For $a\in[0,-\Delta p_{k}]$, the following holds by Taylor's theorem:

\begin{eqnarray*}
q_{k}\left(\left\{ \min\left\{ p_{j},p_{j}^{\prime}+a\right\} \right\} _{j\in\mathcal{A}}\right) & = & q_{k}\left(\left\{ \min\left\{ p_{j},p_{j}+\Delta p_{j}+a\right\} \right\} _{j\in\mathcal{A}}\right)\\
 & = & q_{k}\left(\left\{ p_{j}\right\} _{j\in\mathcal{A}}\right)+\sum_{j\in\widehat{\mathcal{A}}}\frac{\partial q_{k}}{\partial p_{j}}\left(\left\{ p_{m}\right\} _{m\in\mathcal{A}}\right)\cdot\min\left\{ 0,\Delta p_{j}+a\right\} +o\left(\left\Vert \Delta p\right\Vert \right).
\end{eqnarray*}

Then,

\begin{eqnarray*}
 &  & \int_{0}^{-\Delta p_{k}}q_{k}\left(\left\{ \min\left\{ p_{j},p_{j}^{\prime}+a\right\} \right\} _{j\in\mathcal{A}}\right)da\\
 & = & \int_{0}^{-\Delta p_{k}}\left[q_{k}\left(p\right)+\sum_{j\in\widehat{\mathcal{A}}}\frac{\partial q_{k}}{\partial p_{j}}\left(p\right)\cdot\min\left\{ 0,\Delta p_{j}+a\right\} +o\left(\left\Vert \Delta p\right\Vert \right)\right]da\\
 & = & \left(-\Delta p_{k}\right)\cdot q_{k}\left(p\right)+\sum_{j\in\widehat{\mathcal{A}}}\frac{\partial q_{k}}{\partial p_{j}}\left(p\right)\int_{0}^{-\Delta p_{k}}\left(\min\left\{ 0,\Delta p_{j}+a\right\} \right)da+o\left(\left\Vert \Delta p\right\Vert ^{2}\right)
\end{eqnarray*}

Here, 

\begin{eqnarray*}
\int_{0}^{-\Delta p_{k}}\left(\min\left\{ 0,\Delta p_{j}+a\right\} \right)da & = & \begin{cases}
\int_{0}^{-\Delta p_{k}}\left(\Delta p_{j}+a\right)da & \text{if\ }\Delta p_{j}\leq\Delta p_{k}\leq0\\
\int_{0}^{-\Delta p_{j}}\left(\Delta p_{j}+a\right)da & \text{if}\ \Delta p_{k}\leq\Delta p_{j}\leq0
\end{cases}\\
 & = & \begin{cases}
\frac{1}{2}\left(\Delta p_{k}\right)^{2}-\left(\Delta p_{k}\right)\left(\Delta p_{j}\right) & \text{if\ }\Delta p_{j}\leq\Delta p_{k}\leq0\\
-\frac{1}{2}\left(\Delta p_{j}\right)^{2} & \text{if}\ \Delta p_{k}\leq\Delta p_{j}\leq0
\end{cases}\\
 & = & -\frac{1}{2}\left(\Delta p_{j}\right)^{2}+\frac{1}{2}\left(\max\left\{ -\Delta p_{j}+\Delta p_{k},0\right\} \right)^{2}
\end{eqnarray*}

Hence, we obtain:

\begin{eqnarray*}
CV & = & \sum_{k\in\widehat{\mathcal{A}}}\int_{0}^{-\Delta p_{k}}q_{k}\left(\left\{ \min\left\{ p_{j},p_{j}^{\prime}+a\right\} \right\} _{j\in\mathcal{A}}\right)da\ \left(\because\text{Corollary\ \ref{cor:EV_CV_monotone_case}(b)}\right)\\
 & = & \sum_{k\in\widehat{\mathcal{A}}}\left(-\Delta p_{k}\right)\cdot q_{k}\left(p\right)+\sum_{j,k\in\widehat{\mathcal{A}}}\frac{\partial q_{k}}{\partial p_{j}}\left(p\right)\left[-\frac{1}{2}\left(\Delta p_{j}\right)^{2}+\frac{1}{2}\left(\max\left\{ -\Delta p_{j}+\Delta p_{k},0\right\} \right)^{2}\right]da+o\left(\left\Vert \Delta p\right\Vert ^{2}\right)
\end{eqnarray*}

(c). If we assume quasi-linearity, the change in consumer surplus is path-independent, as discussed in Corollary \ref{cor:quasi-linear}. Hence, we can take a straight-line path from $p$ to $p^{\prime}$. Then, we have:

\begin{eqnarray*}
\Delta CS & = & -\sum_{j\in\mathcal{A}}\int_{0}^{1}q_{j}\left(p+a\left(p^{\prime}-p\right)\right)\frac{\partial\left(p_{j}+a\left(p_{j}^{\prime}-p_{j}\right)\right)}{\partial a}da\\
 & = & -\int_{0}^{1}\sum_{j\in\mathcal{A}}\Delta p_{j}\cdot q_{j}\left(p+a\Delta p\right)da
\end{eqnarray*}

By Taylor's theorem, the following holds:

\begin{eqnarray*}
q_{j}\left(p+a\Delta p\right) & = & q_{j}\left(p\right)+\sum_{k\in\mathcal{A}}\frac{\partial q_{j}}{\partial p_{k}}\left(p\right)a\Delta p_{k}+o\left(\left\Vert \Delta p\right\Vert \right)\\
\Delta q_{j} & = & \sum_{k\in\mathcal{A}}\frac{\partial q_{j}}{\partial p_{k}}\left(p\right)\cdot\Delta p_{k}+o\left(\left\Vert \Delta p\right\Vert \right)
\end{eqnarray*}

Then, we obtain:

\begin{eqnarray*}
\Delta CS & = & \int_{0}^{1}\sum_{j\in\mathcal{A}}\Delta p_{j}\cdot q_{j}\left(p+a\Delta p\right)da\\
 & = & \int_{0}^{1}\sum_{j\in\mathcal{A}}\Delta p_{j}\left(q_{j}\left(p\right)+\sum_{k\in\mathcal{A}}\frac{\partial q_{j}}{\partial p_{k}}\left(p\right)a\Delta p_{k}+o\left(\left\Vert \Delta p\right\Vert \right)\right)da\\
 & = & \sum_{j\in\mathcal{A}}\Delta p_{j}\cdot q_{j}\left(p\right)+\sum_{j\in\mathcal{A}}\Delta p_{j}\int_{0}^{1}ada\cdot\sum_{k\in\mathcal{A}}\frac{\partial q_{j}}{\partial p_{k}}\left(p\right)\Delta p_{k}+o\left(\left\Vert \Delta p\right\Vert ^{2}\right)\\
 & = & \sum_{j\in\mathcal{A}}\Delta p_{j}\cdot q_{j}\left(p\right)+\frac{1}{2}\sum_{j\in\mathcal{A}}\Delta p_{j}\Delta q_{j}+o\left(\left\Vert \Delta p\right\Vert ^{2}\right).
\end{eqnarray*}

Because $EV=CV=\Delta CS$ holds under the quasi-linearity, we obtain the statement.

(d). The formulas directly follow from parts (a) and (b).
\end{proof}

\subsection{Partial quasi-linearity (Proof of Corollary \ref{cor:partially-quasi-linear})}

\subsubsection*{Proof of Corollary \ref{cor:partially-quasi-linear}}
\begin{proof}
(a). Following the proof of Lemma \ref{lem:generalized_WDZ} (Generalization of the Williams-Daly-Zachary theorem; Appendix \ref{subsec:Aggregate-CV-and-EV}) and by using $\frac{\partial U_{j}\left(y-p_{j},\eta\right)}{\partial p_{j}}=-\alpha\left(y,\eta\right)\ \forall j\in\mathcal{A}-\{0\}$, $q_{j}\left(p\right)=-\frac{\partial S(p)}{\partial p_{j}}$ holds for $j\in\mathcal{A}-\{0\}$. Then, for any path $C:p\rightarrow p^{\prime}$, the path independence of changes in consumer surplus holds:

\begin{eqnarray*}
-\int_{C:p\rightarrow p^{\prime}}q\left(p\right)\cdot dp & = & \int_{C:p\rightarrow p^{\prime}}\nabla_{p}S\left(p\right)\cdot dp\\
 & = & S\left(p^{\prime}\right)-S\left(p\right)\ \left(\because\text{Gradient\ theorem}\right)
\end{eqnarray*}

(b). In the price increase setting, Corollary \ref{cor:EV_CV_monotone_case} (a) implies $EV=-\int_{\exists C:p\rightarrow p^{\prime}}q\cdot dp$. By the path-independence of changes in consumer surplus, the right hand side is equal to the well-defined changes in consumer surplus.

(c). In the price decrease setting, Corollary \ref{cor:EV_CV_monotone_case} (b) implies $CV=-\int_{\exists C:p\rightarrow p^{\prime}}q\cdot dp$. By the path independence of changes in consumer surplus established in pat (a), the right-hand side is equal to the well-defined changes in consumer surplus.

(d). First,
\begin{eqnarray*}
\Delta\mathcal{W}\left(p\rightarrow p^{\prime};p^{*}\right) & = & CV\left(p\rightarrow p^{*}\right)-CV\left(p^{\prime}\rightarrow p^{*}\right)\\
 & = & -\int_{\exists C_{1}:p\rightarrow p^{*}}q\cdot dp+\int_{\exists C_{2}:p^{\prime}\rightarrow p^{*}}q\cdot dp.
\end{eqnarray*}

By Corollary \ref{cor:partially-quasi-linear}(a), the line integrals $\int_{p\rightarrow p^{*}}q\cdot dp$ and $\int_{p^{\prime}\rightarrow p^{*}}q\cdot dp$ are path independent, and consequently

\begin{eqnarray*}
\Delta\mathcal{W}\left(p\rightarrow p^{\prime};p^{*}\right) & = & -\int_{p\rightarrow p^{\prime}\rightarrow p^{*}}q\cdot dp+\int_{p^{\prime}\rightarrow p^{*}}q\cdot dp\\
 & = & -\int_{p\rightarrow p^{\prime}}q\cdot dp\\
 & = & \Delta CS.
\end{eqnarray*}
\end{proof}
\bibliographystyle{plainnat}
\bibliography{literature}

\clearpage
\setcounter{page}{1}

\begin{center}
\textbf{\Large{}Supplemental Appendix to \\
``Welfare Analysis in Non-Quasi-Linear Discrete Choice Models and Quasi-Linear Approximation''}

\medskip{}

\end{center}
{\Large\par}

\global\long\def\thesection{S\arabic{section}}%
 
\global\long\def\thetable{S\arabic{table}}%

\setcounter{section}{0}
\setcounter{footnote}{0}
\setcounter{table}{0}
\setcounter{lem}{0}
\setcounter{prop}{0}
\setcounter{figure}{0}
\setcounter{equation}{0}
\setcounter{assumption}{0}

\renewcommand{\theassumption}{S\arabic{assumption}}
\renewcommand{\theequation}{S\arabic{equation}}
\renewcommand{\thetable}{S\arabic{table}}
\renewcommand{\thelem}{S\arabic{lem}}
\renewcommand{\theprop}{S\arabic{prop}}
\renewcommand{\theass}{S\arabic{ass}}

\renewcommand{\thefigure}{S\arabic{figure}}

\section{Additional discussions\label{sec:Additional-discussions-supplemental}}

\subsection{Non-unit-demand discrete choice}

In the case of non-unit-demand discrete choice models where consumers can purchase two or more units, it is generally not easy to point-identify consumer welfare changes from observed demand data, mainly due to limited price variation. Note that the assumption of quasi-linearity enables point identification in general settings. The current section clarifies this. \footnote{The non-identification problem due to limited price variation was also discussed in \citet{bhattacharya2015nonparametric} building on the budget-dependent formula. The current discussion adds to this insight by showing how the quasi-linear utility assumption aids point identification.}

Here, suppose that there are three alternatives: buying nothing $\left(j=0\right)$, buying a product $\left(j=1\right)$, or buying two units $\left(j=2\right)$.\footnote{Analogous discussions also hold even when consumers can buy product bundles.} Let $p_{1}$ be the unit price of the product and let $p_{2}$ be the total expenditure required for buying two units. We consider a setting where prices increase from $p_{1}$ to $p_{1}^{\prime}$ and from $p_{2}$ to $p_{2}^{\prime}$. Then, the aggregate equivalent variation is given by:

\begin{eqnarray*}
EV & = & -\int_{0}^{\max\left\{ \Delta p_{1},\Delta p_{2}\right\} }\sum_{k=1}^{2}1\left(\Delta p_{k}\geq a\right)q_{k}\left(\min\left\{ p_{1}+a,p_{1}^{\prime}\right\} ,\min\left\{ p_{2}+a,p_{2}^{\prime}\right\} \right)da
\end{eqnarray*}
Hence, if the demand function $q_{k}\left(p_{1},p_{2}\right)$ is identified, we can compute EV.

Usually, unless quantity discount is introduced, $p_{1}$ and $p_{2}$ satisfy the relationship $p_{2}=2p_{1}$, which implies $\Delta p_{2}=2\Delta p_{1}$. In this setting, $EV$ is given by:

\[
EV=-\int_{0}^{\Delta p_{1}}\left(q_{1}\left(p_{1}+a,2p_{1}+a\right)+q_{2}\left(p_{1}+a,2p_{1}+a\right)\right)da-\int_{\Delta p_{1}}^{2\Delta p_{1}}q_{2}\left(p_{1}^{\prime},2p_{1}+a\right)da
\]
However, the value of $q_{1}\left(p_{1}+a,2p_{1}+a\right)$ is typically not identified from observed data, because $p_{2}=2p_{1}$ holds in the observed data.

If the utility function is quasi-linear, we can identify $EV=CV=\Delta CS$ in this setting. Under quasi-linearity, Corollary \ref{cor:quasi-linear} implies path independence of the change in consumer surplus, and consequently 
\begin{eqnarray*}
EV & = & \Delta CS\\
 & = & -\int_{0}^{1}q_{1}\left(p_{1}+a\Delta p_{1},2p_{1}+2a\Delta p_{1}\right)\frac{\partial\left(p_{1}+a\Delta p_{1}\right)}{\partial a}da\\
 &  & \ \!\ -\int_{0}^{1}q_{2}\left(p_{1}+a\Delta p_{1},2p_{1}+2a\Delta p_{1}\right)\frac{\partial\left(2p_{1}+2a\Delta p_{1}\right)}{\partial a}da\\
 & = & -\Delta p_{1}\int_{0}^{1}q_{1}\left(p_{1}+a\Delta p_{1},2\left(p_{1}+a\Delta p_{1}\right)\right)da-\Delta p_{1}\int_{0}^{1}2q_{2}\left(p_{1}+a\Delta p_{1},2\left(p_{1}+a\Delta p_{1}\right)\right)da
\end{eqnarray*}

Consequently, if the total quantity demanded of the product $Q\left(p_{1}\right)\equiv q_{1}\left(p_{1},2p_{1}\right)+2q_{2}\left(p_{1},2p_{1}\right)$ is identified, we can compute EV via $EV=-\Delta p_{1}\cdot\int_{0}^{1}Q\left(p_{1}+a\Delta p_{1}\right)da=-\int_{p}^{p^{\prime}}Q\left(\widetilde{p}\right)d\widetilde{p}$.

\subsection{Product aggregation\label{subsec:Product-aggregation}}

Here, we consider in what cases product aggregation is justified when the true demand model is the unit-demand discrete choice model. The current study discusses this in line with the empirical example of tariffs analyzed in \citet{amiti2019impact}, although analogous arguments hold even in other settings as well.\footnote{Although not explicitly mentioned, \citet{amiti2019impact}'s approach is analogous to the sufficient statistics approach in that key sufficient statistics is estimated via a reduced-form regressions. Consequently, the current discussion is also informative for the sufficient statistics approach.} 

Suppose that there are multiple products in a market, and let $\mathcal{J}_{D}$ and $\mathcal{J}_{I}$ be the sets of domestic and imported products respectively, and consider a unit-demand discrete choice model. Here, let $q_{I}\equiv\sum_{k\in\mathcal{J}_{I}}q_{k}$ be the total quantity of imported goods quantity. Let $\tau$ be the tariff rate imposed on the imported goods. \citet{amiti2019impact}, assuming product homogeneity, computed the consumer welfare loss due to the tariff by the approximation formula $-\left(\Delta p_{I}\right)\cdot\left(q_{I}+\frac{1}{2}\Delta q_{I}\right)$, where $\Delta p_{I}$ corresponds to the average import price change of the product category.\footnote{\citet{amiti2019impact} inferred $\Delta q_{I}$ by estimating the elasticity of the import demand by regression.}

Corollary \ref{cor:EV_CV_monotone_case} suggests that the equivalent variation under a tariff rate increase is given by:

\begin{eqnarray}
EV & = & -\int_{0}^{\max_{k\in\mathcal{\mathcal{J}}_{I}}\left\{ p_{k}^{\prime}-p_{k}\right\} }\sum_{k\in\mathcal{\mathcal{J}}_{I}}1\left(p_{k}^{\prime}-p_{k}\geq a\right)q_{k}\left(\left\{ \min\left\{ p_{j}+a,p_{j}^{\prime}\right\} \right\} _{j\in\mathcal{A}}\right)da\nonumber \\
 &  & -\int_{0}^{\max_{k\in\mathcal{\mathcal{J}}_{D}}\left\{ p_{k}^{\prime}-p_{k}\right\} }\sum_{k\in\mathcal{\mathcal{J}}_{D}}1\left(p_{k}^{\prime}-p_{k}\geq a\right)q_{k}\left(\left\{ \min\left\{ p_{j}+a,p_{j}^{\prime}\right\} \right\} _{j\in\mathcal{A}}\right)da.\label{eq:EV_tariff}
\end{eqnarray}

\paragraph*{The case without domestic price changes}

If we can assume that the imported product price change is common across variables$\left(\Delta p_{k}=\Delta p_{I}\ \forall k\in\mathcal{J}_{I}\right)$, Proposition \ref{prop:second_order_approx} (d) suggests that the first term is equal to 

\begin{eqnarray*}
 &  & -\int_{0}^{\max_{k\in\mathcal{\mathcal{J}}_{I}}\left\{ p_{k}^{\prime}-p_{k}\right\} }\sum_{k\in\mathcal{\mathcal{J}}_{I}}1\left(p_{k}^{\prime}-p_{k}\geq a\right)q_{k}\left(\left\{ \min\left\{ p_{j}+a,p_{j}^{\prime}\right\} \right\} _{j\in\mathcal{A}}\right)da\\
 & = & -\int_{0}^{\Delta p_{I}}q_{I}\left(p_{I}+a,p_{D}\right)da\\
 & = & -\left(\Delta p_{I}\right)\cdot\left(q_{I}+\frac{1}{2}\Delta q_{I}\right)+o\left(\left|\Delta p_{I}\right|^{2}\right),\ \left(\because\text{Taylor's theorem}\right)
\end{eqnarray*}
where $p_{D}$ denotes domestic product prices. This discussion suggests that, even in a discrete choice model with non-quasi-linear utility, using $-\left(\Delta p_{I}\right)\cdot\left(q_{I}+\frac{1}{2}\Delta q_{I}\right)$ is valid as an approximation of the equivalent variation due to the tariff, provided that price-change heterogeneity within the product category is small.

\paragraph*{The case with domestic price changes\protect\footnote{The current discussion is closely related to cost-benefit analysis of policies affecting both primary and secondary markets (cf. \citet{Boardman_CBA}).}}

Here, we further assume quasi-linearity of the utility function. Then, the line integral of the changes in consumer surplus is path-independent even under multiple price changes (cf. Corollary \ref{cor:quasi-linear}). Consider a path $\left(p_{I},p_{D}\left(p_{I}\right)\right)$, where $p_{D}\left(p_{I}\right)$ denotes the equilibrium domestic product prices given imported product prices $p_{I}$. Then, path independence implies:

\begin{eqnarray*}
EV & = & \Delta CS\\
 & = & -\int_{p_{I}}^{p_{I}^{\prime}}q_{I}\left(\widetilde{p_{I}},p_{D}\left(\widetilde{p_{I}}\right)\right)\cdot d\widetilde{p_{I}}-\int_{p_{I}}^{p_{I}^{\prime}}q_{S}\left(\widetilde{p_{I}},p_{S}\left(\widetilde{p_{I}}\right)\right)\cdot d\widetilde{p_{I}}
\end{eqnarray*}

Note that $\int_{p_{I}}^{p_{I}^{\prime}}q_{S}\left(\widetilde{p_{I}},p_{S}\left(\widetilde{p_{I}}\right)\right)d\widetilde{p_{I}}$ is equal to the domestic goods producers' producer surplus change $\Delta PS_{D}$ if domestic producers are perfectly competitive. Hence, if the imported product price change is common $\left(\Delta p_{k}=\Delta p_{I}\ \forall k\in\mathcal{J}_{I}\right)$, $-\int_{p_{I}}^{p_{I}^{\prime}}q_{I}\left(\widetilde{p_{I}},p_{D}\left(\widetilde{p_{I}}\right)\right)\cdot d\widetilde{p_{I}}$, which can be approximated by $-\left(\Delta p_{I}\right)\cdot\left(q_{I}+\frac{1}{2}\Delta q_{I}\right)$, satisfies

\begin{eqnarray*}
-\left(\Delta p_{I}\right)\cdot\left(q_{I}+\frac{1}{2}\Delta q_{I}\right) & \approx & -\int_{p_{I}}^{p_{I}^{\prime}}q_{I}\left(\widetilde{p_{I}},p_{D}\left(\widetilde{p_{I}}\right)\right)\cdot d\widetilde{p_{I}}\\
 & = & \Delta CS+\Delta PS_{D}.
\end{eqnarray*}

Consequently, when we allow for the domestic price changes, the expression $-\left(\Delta p_{I}\right)\cdot\left(q_{I}+\frac{1}{2}\Delta q_{I}\right)$ employed in \citet{amiti2019impact} can be interpreted as the consumer surplus change and the domestic producer surplus change, under the assumptions of quasi-linear utility and perfect competition among domestic producers.

\subsection{Sufficient statistics\label{subsec:Sufficient-statistics}}

The sufficient statistics approach, which typically relies on the value of marginal effect of a tax or subsidy change on social welfare, is prevalent especially in public finance (cf. \citet{chetty2009sufficient}, \citet{kleven2021sufficient}). The consumer welfare formulas presented in the current study can be applied within this framework. Proposition \ref{prop:suff_stat} formalizes this result.
\begin{prop}
\label{prop:suff_stat}Let $\widehat{\mathcal{A}}$ be the set of alternatives with price changes. Let $\tau$ be the baseline tax parameter, and let $\tau^{\prime}$ be the counterfactual value. Suppose that the tax pass-through rate is 1 for all the alternatives. Then, $EV_{+}^{\prime}\left(\tau;\tau\right)\equiv\lim_{\tau\rightarrow\tau_{0}}\frac{EV\left(\tau\rightarrow\tau^{\prime}\right)-0}{\tau^{\prime}-\tau}$ satisfies the following:

(a). (Unit tax) If $\Delta p_{k}=\tau^{\prime}-\tau\geq0\ \forall k\in\widehat{\mathcal{A}}$, $EV_{+}^{\prime}\left(\tau;\tau\right)=-\sum_{k\in\widehat{\mathcal{A}}}q_{k}$holds.

(b). (Ad valorem tax) If $\Delta p_{k}=\left(\tau^{\prime}-\tau\right)p_{k}\geq0\ \forall k\in\widehat{\mathcal{A}}$, $EV_{+}^{\prime}(\tau;\tau)=-\sum_{k\in\widehat{\mathcal{A}}}p_{k}q_{k}$ holds.
\end{prop}

\subsection{Outside option shares\label{subsec:Outside-option-shares}}

In empirical applications, an outside option (the no-purchase alternative) is typically included in discrete choice models. However, the number of consumers choosing the outside option is often unobserved, and practitioners sometimes impose ad-hoc values for the outside-option share (cf. studies utilizing \citet{berry1995automobile}'s BLP framework).

The results in Corollary \ref{cor:EV_CV_monotone_case} suggest that, as long as the demand functions $\left\{ q_{j}\left(p\right)\right\} _{j\in\widehat{\mathcal{A}}}$ are identified, we do not need to specify the outside-option quantity (or, equivalently, the market size) to evaluate EV under price increases or CV under price decreases. This implies that even parametric models with misspecified market size can yield largely valid estimates of consumer welfare changes, provided that counterfactual quantities of products are approximated well by the model.\footnote{Some recent studies employing parametric utility specifications estimate the market size directly (cf. \citet{bugni2026demand} and papers cited therein.) Note that the fully nonparametric estimation method by \citet{compiani2022market} does not require specifying the market size.}

\subsection{Product-dependent price coefficients\label{subsec:Product-dependent-price-coefficient}}

Models with product-dependent price coefficients have been used in some empirical studies to flexibly estimate consumer demand.\footnote{See Table 1 of \citet{monardo2025product} for literature review.} Although theoretical justifications for these models have remained unclear in previous studies, such specifications can be rationalized within a non-quasi-linear framework.

Suppose that consumer $i$'s utility is given by:

\begin{eqnarray*}
\begin{cases}
v_{ij}= & f\left(y-p_{j},\alpha_{j}\right)+\mu_{ij}+\epsilon_{ij}\\
v_{i0}= & f\left(y,\alpha_{0}\right)+\epsilon_{i0}
\end{cases}
\end{eqnarray*}

The terms $v_{ij}$ and $v_{i0}$ represent utility when choosing alternative $j$ and the outside option respectively. The parameter $\alpha_{j}$ captures product $j$'s quality or attribute as it interacts with residual income. Note that this general specification allows for complementarity between consumption of the outside goods and product $j$.

Because only utility differences between alternatives affect consumer choices in unit-demand discrete choice models, we can equivalently define the following utility, which yields the same decision:

\begin{eqnarray*}
\begin{cases}
\widetilde{v_{ij}}= & f\left(y-p_{j},\alpha_{j}\right)-f\left(y,\alpha_{0}\right)+\mu_{ij}+\epsilon_{ij}\\
\widetilde{v_{i0}}= & \epsilon_{i0}
\end{cases}
\end{eqnarray*}

If we specify $f\left(y-p_{j},\alpha_{j}\right)=\alpha_{j}\left(y-p_{j}\right)$ and $f\left(y,\alpha_{0}\right)=\alpha_{0}y$, we obtain:

\begin{eqnarray*}
\begin{cases}
\widetilde{v_{ij}}= & \left(\alpha_{j}-\alpha_{0}\right)y-\alpha_{j}p_{j}+\mu_{ij}+\epsilon_{ij}\\
\widetilde{v_{i0}}= & \epsilon_{i0}
\end{cases}
\end{eqnarray*}

Consequently, we obtain the following utility representation:

\begin{eqnarray*}
\begin{cases}
\widetilde{v_{ij}}= & -\alpha_{j}p_{j}+\widetilde{\mu_{ij}}+\epsilon_{ij}\\
\widetilde{v_{i0}}= & \epsilon_{i0},
\end{cases}
\end{eqnarray*}
where $\widetilde{\mu_{ij}}\equiv\left(\alpha_{j}-\alpha_{0}\right)y+\widetilde{\mu_{ij}}$. This yields the standard product-dependent price coefficient model.

\subsection{Computational cost for evaluating EV/CV\label{subsec:Computation-CV-EV}}

Analysts often emphasize computational cost, as excessively high computational burden can hinder the practical adoption of certain methods or formulas. For the consumer welfare expressions developed in this study, numerical evaluation is generally straightforward and typically requires less computational effort than parameter estimation, although it involves greater computation than cases where an analytical log-sum formula is available. To illustrate this point, we focus below on EV under a uniform price-increase scenario; analogous arguments apply in other settings as well.

As shown in Corollary \ref{cor:EV_CV_monotone_case}(a), EV in the price-increase case is given by 
\[
EV=-\int_{0}^{\max_{k\in\mathcal{A}}\left\{ p_{k}^{\prime}-p_{k}\right\} }\sum_{k\in\mathcal{A}}1\left(p_{k}^{\prime}-p_{k}\geq a\right)\cdot q_{k}\left(\left\{ \min\left\{ p_{j}+a,p_{j}^{\prime}\right\} \right\} _{j\in\mathcal{A}}\right)da.
\]
Because this expression involves an integral without a closed-form solution in general, we should rely on numerical integration. However, the function to be integrated, $\sum_{k\in\mathcal{A}}1\left(p_{k}^{\prime}-p_{k}\geq a\right)\cdot q_{k}\left(\left\{ \min\left\{ p_{j}+a,p_{j}^{\prime}\right\} \right\} _{j\in\mathcal{A}}\right)$, can be non-smooth at kink points. In general, accurately integrating a non-smooth function over the entire interval at once is challenging. Hence, we partition the domain at the kink points and use the equivalent representation:

\begin{eqnarray*}
EV & = & -\sum_{m=1}^{M}\int_{x_{m}}^{x_{m+1}}1\left(p_{k}^{\prime}-p_{k}\geq a\right)\cdot q_{k}\left(\left\{ \min\left\{ p_{j}+a,p_{j}^{\prime}\right\} \right\} _{j\in\mathcal{A}}\right)da,
\end{eqnarray*}
where $x_{m}$ denotes the $m$-th kink point, and the set $\left\{ x_{m}\right\} _{m=1,\cdots,M}$ corresponds to $\left\{ \left\{ p_{k}^{\prime}-p_{k}\right\} _{k\in\mathcal{A}},0\right\} $.

The function to be integrated on $\left[0,\max_{k\in\mathcal{A}}\left\{ p_{k}^{\prime}-p_{k}\right\} \right]$, $1\left(p_{k}^{\prime}-p_{k}\geq a\right)\cdot q_{k}\left(\left\{ \min\left\{ p_{j}+a,p_{j}^{\prime}\right\} \right\} _{j\in\mathcal{A}}\right)$, is smooth on each interval $\left[x_{m},x_{m+1}\right]$. Integrals of smooth functions can be efficiently computed via Gauss-Legendre integration (cf. Chapter 7.2 of \citet{judd1998numerical}).\footnote{An alternative approach is to apply an adaptive-quadrature routine to the entire interval, as implemented in several built-in packages (e.g., the integral function in MATLAB and the integrate function in R). However, numerical experiments in the present study indicate that such routines typically require substantially more function evaluations than the piecewise Gauss--Legendre method, particularly when high numerical precision is desired.}

These observations imply that the demand functions in the form of $q_{k}\left(\left\{ \min\left\{ p_{j}+a,p_{j}^{\prime}\right\} \right\} _{j\in\mathcal{A}}\right)$ must be evaluated $\ensuremath{n_{node}\times}|\mathcal{A}|$ times when $n_{node}$ quadrature nodes are used per subinterval. Although the number of subintervals scales with the number of alternatives (e.g., 100), only a small number of nodes (e.g., 3--5) per subinterval is typically sufficient for high accuracy, provided that each subinterval is not excessively wide.\footnote{If all price changes are identical, there is only a single interval, and the resulting computational burden becomes substantially smaller.}

Moreover, this computational burden is modest relative to that incurred during parameter estimation. To illustrate this, consider the widely used random-coefficients logit demand framework estimated with market-level data (cf. \citet{berry1995automobile}), which typically involves discrete choice environments with tens or hundreds of alternatives. Under the commonly applied Nested Fixed Point approach using the BLP contraction mapping, roughly ten demand-vector evaluations are required for each candidate parameter vector, even when acceleration techniques are employed (cf. \citet{fukasawa2026fast}). Because nonlinear optimization typically requires several tens of iterations, and multiple starting values are recommended to ensure global convergence to the global optimum, the overall estimation procedure entails thousands of demand-vector evaluations.

In contrast, consumer welfare computation requires approximately 500 demand-vector evaluations in a setting with 100 alternatives and 5 quadrature nodes per subinterval. Thus, the computational burden associated with welfare calculations is modest relative to parameter estimation. Furthermore, unlike estimation procedures that rely on nonlinear optimization, consumer welfare computation involves direct quadrature and does not suffer from non\nobreakdash-convergence issues.

\subsection{Relationship with \citet{dagsvik2005compensating}'s formula\label{subsec:Relationship-with-DK-formula}}

In empirical applications, \citet{dagsvik2005compensating}'s formula has been widely applied to compute CVs for discrete choice models with income effects. We show below that, although their representations differ, \citet{dagsvik2005compensating}'s formula for additive random utility models is equivalent to the formulas presented in the current study and \citet{bhattacharya2018empirical}'s formula in the unit-demand discrete choice models we focus on. Here, we consider a setting where only prices change, and consumers' budgets remain constant. The aim of the following discussion is to clarify that the previously and newly proposed formulas are mathematically equivalent, despite their different appearances.

First, let the utility of a consumer choosing alternative $j$ be $v_{j}\left(y-p_{j}\right)+\epsilon_{j}$, where $\epsilon_{j}$ denotes an idiosyncratic utility shock independent of budget $y$.\footnote{To simplify exposition without loss of generality, we suppress consumer heterogeneity in $v_{j}\left(y-p_{j}\right)$.} To align our notation with \citet{dagsvik2005compensating}, let $H_{k}$ denote the partial derivative of the joint cumulative distribution $H\left(\left\{ \epsilon_{k}\right\} _{k\in\mathcal{A}}\right)$ concerning $k$-th argument, and define

\begin{eqnarray*}
I_{j}\left(p_{j},y,p_{j}^{\prime},z\right) & =1\left[v_{j}\left(y-p_{j}\right)-v_{j}\left(z-p_{j}^{\prime}\right)>0\right].
\end{eqnarray*}
We further define the expenditure function $Y\left(p^{\prime},u,\epsilon\right)$ satisfying the following condition:

\[
u=\max_{k\in\mathcal{A}}\left\{ v_{k}\left(Y\left(p^{\prime},u,\epsilon\right)-p_{k}^{\prime}\right)+\epsilon_{k}\right\} 
\]

The function $h_{j}$ is defined by:

\begin{eqnarray*}
h_{j}\left(p_{j},y,p_{j}^{\prime},z\right) & \equiv & \max\left\{ v_{j}\left(y-p_{j}\right),v_{j}\left(z-p_{j}^{\prime}\right)\right\} 
\end{eqnarray*}

Finally, the indirect utility $W\left(p,y;\epsilon\right)$ is defined by:

\[
W\left(p,y;\epsilon\right)\equiv\max_{k\in\mathcal{A}}\left\{ v_{k}\left(y-p_{k}\right)+\epsilon_{k}\right\} 
\]

Then, we obtain the following statement.
\begin{prop}
\label{prop:equivalence_statements}The following holds:

\begin{eqnarray*}
 &  & Pr\left(cv\left(y,\epsilon\right)\leq a|y\right)=\sum_{k\in\mathcal{A}}1\left(p_{k}^{\prime}-p_{k}\leq a\right)\cdot s_{k}\left(\left\{ \max\left\{ y-p_{j},y+a-p_{j}^{\prime}\right\} \right\} _{j\in\mathcal{A}}\right)\\
 & \Leftrightarrow & Pr\left(Y\left(p^{\prime},W\left(p,y,\epsilon\right),\epsilon\right)\geq z\right)=\sum_{k\in\mathcal{A}}I_{k}\left(p_{k},y,p_{k}^{\prime},z\right)\cdot\int H_{k}\left(\left\{ u-h_{k}\left(p,y,p^{\prime},z\right)\right\} _{j\in\mathcal{A}}\right)du
\end{eqnarray*}
where $z=y-a$.
\end{prop}
The first equation corresponds to the formula developed in \citet{bhattacharya2018empirical} (cf. Proposition \ref{prop:ev_cv_distribution_y} in Appendix \ref{subsec:Distribution-of-CV-EV-proof}), whereas the second equation corresponds to the formula in Corollary 2 of \citet{dagsvik2005compensating}. The proposition confirms that these two formulas are equivalent in additive random utility models.

\section{Proofs\label{sec:Proof-supplement}}

\subsection{Relationship with \citet{dagsvik2005compensating}'s formula (Proof of Proposition \ref{prop:equivalence_statements})}

By the definition of $cv$, 
\begin{equation}
cv\left(y,\epsilon\right)=y-Y\left(p^{\prime},W\left(p,y,\epsilon\right)\right)\label{eq:cv_def_eq}
\end{equation}
 holds. In addition, since $v_{k}\left(\cdot\right)$ is strictly increasing, 

\begin{eqnarray}
I_{k}\left(p_{k},y,p_{k}^{\prime},y-a\right) & \equiv & 1\left[v_{k}\left(y-p_{k}\right)>v_{k}\left(y-a-p_{k}^{\prime}\right)\right]\nonumber \\
 & = & 1\left[y-p_{k}>y-a-p_{k}^{\prime}\right]\nonumber \\
 & = & 1\left[p_{k}-p_{k}^{\prime}<a\right].\label{eq:I_k_eq}
\end{eqnarray}

Choice probability $s_{k}\left(\cdot\right)$ satisfies the following:

\begin{eqnarray*}
s_{k}\left(\left\{ v_{j}\left(y-p_{j}\right)\right\} _{j\in\mathcal{A}}|y\right) & = & \int H_{k}\left(\left\{ u-v_{j}\left(y-p_{j}\right)\right\} _{j\in\mathcal{A}}\right)du,
\end{eqnarray*}
which implies the following:

\begin{eqnarray}
s_{k}\left(\left\{ \max\left\{ y-p_{j},y-a-p_{j}^{\prime}\right\} \right\} _{j\in\mathcal{A}}|y\right) & = & s_{k}\left(\left\{ \max\left\{ v_{j}\left(y-p_{j}\right),v_{j}\left(y-a-p_{j}^{\prime}\right)\right\} \right\} _{j\in\mathcal{A}}|y\right)\nonumber \\
 & = & s_{k}\left(\left\{ h_{j}\left(p_{j},y,p_{j}^{\prime},y-a\right)\right\} _{j\in\mathcal{A}}|y\right)\nonumber \\
 & = & \int H_{k}\left(\left\{ u-h_{j}\left(p_{j},y,p_{j}^{\prime},y-a\right)\right\} _{j\in\mathcal{A}}\right)du\label{eq:choice_prob_eq}
\end{eqnarray}

Using these, we obtain:

\begin{eqnarray*}
 &  & Pr\left(cv\leq a|y\right)=\sum_{k\in\mathcal{A}}1\left(p_{k}-p_{k}^{\prime}\leq a\right)\cdot s_{k}\left(\left\{ \max\left\{ y-p_{j},y-a-p_{j}^{\prime}\right\} \right\} _{j\in\mathcal{A}}|y\right)\\
 & \Leftrightarrow & Pr\left(y-Y\left(p^{\prime},W\left(p,y\right)\right)\leq a\right)=\\
 &  & \ \ \ \sum_{k\in\mathcal{A}}\left(I_{k}\left(p_{k},y,p_{k}^{\prime},y-a\right)\right)\cdot s_{k}\left(\left\{ \max\left\{ y-p_{j},y-a-p_{j}^{\prime}\right\} \right\} _{j\in\mathcal{A}}|y\right)\ \left(\because(\ref{eq:cv_def_eq}),(\ref{eq:I_k_eq})\right)\\
 & \Leftrightarrow & Pr\left(Y\left(p^{\prime},W\left(p,y\right)\right)\geq y-a\right)=\\
 &  & \ \ \ \sum_{k\in\mathcal{A}}I_{k}\left(p_{k},y,p_{k}^{\prime},y-a\right)\cdot\int H_{k}\left(\left\{ u-h_{j}\left(p_{j},y,p_{j}^{\prime},y-a\right)\right\} _{j\in\mathcal{A}}\right)du\ \left(\because(\ref{eq:choice_prob_eq})\right)\\
 & \Leftrightarrow & Pr\left(Y\left(p^{\prime},W\left(p,y\right)\right)\geq z\right)=\\
 &  & \ \ \ \sum_{k\in\mathcal{A}}I_{k}\left(p_{k},y,p_{k}^{\prime},z\right)\cdot\int H_{k}\left(\left\{ u-h_{j}\left(p_{j},y,p_{j}^{\prime},z\right)\right\} _{j\in\mathcal{A}}\right)du
\end{eqnarray*}

\subsection{Sufficient statistics (Proof of Proposition \ref{prop:suff_stat})}
\begin{proof}
In the following proof, let $\Delta\tau\equiv\tau^{\prime}-\tau$.

(a). By Proposition \ref{prop:second_order_approx} (a), 

\[
EV(\Delta\tau)=-\sum_{k\in\widehat{\mathcal{A}}}\Delta\tau\cdot q_{k}-\sum_{j,k\in\widehat{\mathcal{A}}}\left[\frac{1}{2}\left(\Delta\tau\right)^{2}-\frac{1}{2}\left(\max\left\{ -\Delta\tau+\Delta\tau,0\right\} \right)^{2}\right]\frac{\partial q_{k}}{\partial p_{j}}+o\left(\left(\Delta\tau\right)^{2}\right)
\]

Hence, 

\begin{eqnarray*}
 &  & EV_{+}^{\prime}(\Delta\tau=0)\\
 & = & \lim_{\Delta\tau\rightarrow+0}\frac{\left[-\sum_{k\in\widehat{\mathcal{A}}}\Delta\tau\cdot q_{k}-\sum_{j,k\in\widehat{\mathcal{A}}}\left[\frac{1}{2}\left(\Delta\tau\right)^{2}-\frac{1}{2}\left(\max\left\{ -\Delta\tau+\Delta\tau,0\right\} \right)^{2}\right]\frac{\partial q_{k}}{\partial p_{j}}+o\left(\left(\Delta\tau\right)^{2}\right)\right]}{\Delta\tau}\\
 & = & \lim_{\Delta\tau\rightarrow+0}\left[-\sum_{k\in\widehat{\mathcal{A}}}q_{k}-\sum_{j,k\in\widehat{\mathcal{A}}}\left[\frac{1}{2}\Delta\tau\right]\frac{\partial q_{k}}{\partial p_{j}}+o\left(\Delta\tau\right)\right]\\
 & = & -\sum_{k\in\widehat{\mathcal{A}}}q_{k}.
\end{eqnarray*}

(b). By Proposition \ref{prop:second_order_approx} (a), 

\[
EV(\Delta\tau)=-\sum_{k\in\widehat{\mathcal{A}}}\Delta\tau\cdot p_{k}\cdot q_{k}-\sum_{j,k\in\widehat{\mathcal{A}}}\left[\frac{1}{2}\left(\Delta\tau\cdot p_{k}\right)^{2}-\frac{1}{2}\left(\max\left\{ -\Delta\tau\cdot p_{j}+\Delta\tau\cdot p_{k},0\right\} \right)^{2}\right]\frac{\partial q_{k}}{\partial p_{j}}+o\left(\left(\Delta\tau\right)^{2}\right)
\]

Hence, 

\begin{eqnarray*}
 &  & EV_{+}^{\prime}(\Delta\tau=0)\\
 & = & \lim_{\Delta\tau\rightarrow+0}\frac{\left[-\left(\Delta\tau\right)\sum_{k\in\widehat{\mathcal{A}}}p_{k}q_{k}-\sum_{j,k\in\widehat{\mathcal{A}}}\left[\frac{1}{2}\left(p_{k}\Delta\tau\right)^{2}-\frac{1}{2}\left(\max\left\{ -p_{j}\Delta\tau+p_{k}\Delta\tau,0\right\} \right)^{2}\right]\frac{\partial q_{k}}{\partial p_{j}}+o\left(\left(\Delta\tau\right)^{2}\right)\right]}{\Delta\tau}\\
 & = & \lim_{\Delta\tau\rightarrow+0}\left[-\sum_{k\in\widehat{\mathcal{A}}}p_{k}q_{k}-\sum_{j,k\in\widehat{\mathcal{A}}}\left[\frac{1}{2}\Delta\tau\cdot p_{k}^{2}-\frac{1}{2}\Delta\tau\left(\max\left\{ -p_{j}+p_{k},0\right\} \right)^{2}\right]\frac{\partial q_{k}}{\partial p_{j}}+o\left(\Delta\tau\right)\right]\\
 & = & -\sum_{k\in\widehat{\mathcal{A}}}p_{k}q_{k}
\end{eqnarray*}
\end{proof}

\end{document}